\documentclass[11pt]{article}
\usepackage[T1]{fontenc}
\usepackage[utf8]{inputenc}
\usepackage{lmodern,microtype}
\usepackage[a4paper,margin=27mm]{geometry}
\usepackage{amsmath,amssymb,amsthm,mathtools}
\usepackage{enumitem,booktabs}
\usepackage{tikz}
\usetikzlibrary{arrows.meta,calc,positioning}
\usepackage[colorlinks=true,linkcolor=blue!45!black,citecolor=blue!45!black,urlcolor=blue!45!black]{hyperref}
\newcounter{algorithm}
\usepackage{caption}
\newtheorem{theorem}{Theorem}[section]
\newtheorem{lemma}[theorem]{Lemma}
\newtheorem{corollary}[theorem]{Corollary}
\theoremstyle{definition}
\newtheorem{definition}[theorem]{Definition}

\newcommand{\CR}{\operatorname{CR}}
\newcommand{\OPT}{\operatorname{OPT}}

\newif\ifshowreview
\showreviewtrue
\definecolor{reviewink}{RGB}{142,16,126}

\title{\bf Searching for a Mobile Target on a Line with Crash-Faulty Robots}
\author{Evangelos Kranakis\\
\small School of Computer Science, Carleton University\\
\small Ottawa, Ontario, K1S 5B6, Canada\\
\small kranakis@scs.carleton.ca
}
\date{}

\begin{document}
\maketitle
\ifshowreview
\begin{center}
\end{center}
\fi

\begin{abstract}
We consider deterministic search on the real line by $k$ unit-speed robots starting at the origin. A target starts at an unknown position of absolute value at least $1$ and moves away from the origin at a known constant speed $0\le v<1$. At most $f<k$ robots may fail to detect or report the target; such faults need not otherwise be observable. Search ends when a reliable robot intercepts the target. We extend the proportional schedules for stationary targets and prove a matching lower bound using a weighted interval-cover potential. If $k\ge2f+2$, the optimal competitive ratio is $1$. Otherwise, writing $\rho=(2f+2-k)/k$, it is
\[
1+2\frac{(1+\rho)^{1+\rho}}{\rho^\rho}
\frac{(1+v)^\rho}{(1-v)^{1+\rho}}.
\]
The lower bound applies to arbitrary continuous trajectories of speed at most $1$. The construction uses no communication between the robots.


mathematics in relation to computer science).
\end{abstract}

\section{Introduction}
Linear search is a basic model of exploration under uncertainty: a robot knows that a target lies on one of two rays but does not know which ray or how far it must travel. Multiple robots can explore the two directions concurrently, but undetectable failures of target detection require redundant visits. 

For stationary targets, Czyzowicz, Kranakis, Krizanc, Narayanan, and Opatrny introduced proportional schedules for search with faulty robots~\cite{CKKNO}. Kupavskii and Welzl proved a matching lower bound by reducing fault tolerance to multiple coverage of pairs of points and analyzing a multiplicative potential~\cite{KW}. This paper extends these two ideas to an outward-moving target of known speed. The upper bound adapts the cone containing the proportional schedule. In the lower bound, the ordinary cumulative travel load becomes a weighted load with multiplier $(1+v)/(1-v)$.

\subsection{Model and fault assumptions}
There are $k\ge1$ robots labeled $0,\ldots,k-1$ and an integer $f$ with $0\le f<k$. All robots start at the origin at time $0$. A robot trajectory $x(t)$ is continuous and satisfies
\begin{equation}\label{eq:lipschitz}
|x(t)-x(t')|\le |t-t'|\qquad(t,t'\ge0).
\end{equation}
The lower bound allows this full class of trajectories. The algorithm uses speed exactly $1$, with instantaneous turns. Robots know $k,f,v$ and share the origin, an orientation, and the time scale.

Write the target's initial position as $d=\sigma D$, where $D\ge1$ and $\sigma\in\{-1,+1\}$. Its trajectory is
\begin{equation}\label{eq:target}
z_{\sigma,D}(t)=\sigma(D+vt),\qquad 0\le v<1.
\end{equation}
The robots know $v$, but neither $D$ nor $\sigma$. A reliable robot detects the target upon interception, meaning equality of their positions at the same time. There is no remote visibility. Search is complete at the first reliable interception; it is not necessary for all reliable robots to reach the target or learn its location.

\paragraph{Meaning of crash faults.}
We use the target-detection omission model of~\cite{CKKNO,KW}. At most $f$ robots may be faulty. A faulty robot may fail to report an interception, may keep following its prescribed motion, and may also stop. Faults do not obstruct reliable robots or produce false target reports. In particular, the adversary is allowed to make faulty robots indistinguishable from reliable ones before target detection. No independent fault detector is assumed.

The upper bound needs no communication. For the lower bound, ordinary communication may be allowed, provided target-detection faults can remain indistinguishable in the no-report execution. The result does not assert a lower bound for a different model in which all faulty robots are identified at time zero. For example, two initially identified reliable robots can simply travel in opposite directions.

\subsection{Competitive ratio and notation}
For a deterministic algorithm $A$, let $T_A^{k,f}(v,\sigma D)$ be the supremum, over admissible fault executions involving at most $f$ robots, of the first reliable interception time. It is $+\infty$ if interception need not occur. An omniscient group sends every robot along the correct ray. Since $f<k$, at least one succeeds, and
\begin{equation}\label{eq:opt}
T_{\OPT}(v,\sigma D)=\frac{D}{1-v}.
\end{equation}
Indeed, every interception time satisfies $t\ge D+vt$ by the speed constraint, and direct pursuit attains equality. Define
\begin{equation}\label{eq:cr}
\CR_A^{k,f}(v)=\sup_{\substack{D\ge1\\\sigma\in\{-1,+1\}}}
\frac{(1-v)T_A^{k,f}(v,\sigma D)}{D},
\quad
\CR_{\mathrm{det}}^{k,f}(v)=\inf_A\CR_A^{k,f}(v),
\end{equation}
where the infimum is over correct deterministic algorithms. 

We use the parameters
\begin{equation}\label{eq:parameters}
m=f+1,\qquad s=2m-k,\qquad q=\frac{1+v}{1-v}.
\end{equation}
To interpret $m$ and $s$, fix $D$ and consider the paths the robots follow
as long as nobody reports a discovery. Compare two possible targets, one
starting at $+D$ and the other at $-D$. For each possibility, at least
$m$ distinct robots must meet that target on these paths by the promised
deadline. Otherwise the adversary could make all the robots that meet it
silent, using at most $f$ faults.

For this fixed distance and deadline, let $H_+$ be the set of labels
of robots that meet the target starting at $+D$ by the deadline on
the no-report paths. Define $H_-$ in the same way for $-D$.
A robot that meets the same target several times counts only once in
that set. A robot that meets both hypothetical targets belongs to both sets.

How many robots must belong to both sets? The sum $|H_+|+|H_-|$ is at
least $2m$. It counts each robot in the union once and each robot in
the intersection one additional time. Since the union contains at most
$k$ labels, at least $\max\{0,2m-k\}=\max\{0,s\}$ robots belong to both
sets. For example, with $k=3$ and $f=1$, we could have
$H_+=\{0,1\}$ and $H_-=\{1,2\}$. Robot~$1$ then covers both
possibilities for this $D$. A different robot may play that role for another
$D$. Only one target is present in any actual execution.

The third parameter $q$ determines how quickly the turning distances must
grow in our schedule. It equals $1$ for a stationary target and increases
with $v$.

In the nontrivial regime $m\le k<2m$, the fraction $\rho=s/k$ describes the required overlap between the two sides. For compact displays we also abbreviate a factor depending only on $\rho$ by $C_\rho$, and the claimed optimal ratio by $R_*$. These abbreviations mean
\begin{equation}\label{eq:rho}
\rho=\frac{s}{k}\in(0,1],\qquad
C_\rho=\frac{(1+\rho)^{1+\rho}}{\rho^\rho},\qquad
R_*=1+\frac{2}{1-v}q^\rho C_\rho.
\end{equation}

\subsection{Related work}\label{subsec:related}
The literature relevant to this problem has four main strands: competitive search for a stationary target, search for a moving target under different knowledge assumptions, redundancy against silent detection failures, and verification in the presence of Byzantine reports. Results from these strands are comparable only after specifying the target's motion, the information known to the searchers, and the event that completes the search.

\paragraph{Classical linear search and the cow-path problem.}
The origins of linear search lie in Bellman's search problem~\cite{Bellman} and Beck's analysis~\cite{Beck}. These early formulations include optimization of expected search time under a prescribed distribution for the target location. Beck and Newman~\cite{BeckNewman} subsequently studied minimax formulations when the distribution is unknown. This distinction matters: minimizing a distribution-dependent expectation is not the same objective as minimizing the worst-case competitive ratio in~\eqref{eq:cr}.

The geometric online-search formulation was developed by Baeza-Yates, Culberson, and Rawlins~\cite{BCR}. On the infinite line, a single unit-speed searcher with no directional information has optimal deterministic competitive ratio $9$ for a stationary target when a positive lower bound on its distance is known, as in our assumption $D\ge1$. Alternating excursions with geometrically increasing turning distances yield the familiar doubling strategy. The line can also be viewed as a two-ray star, making it the simplest instance of the multi-ray cow-path problem. These results supply the fault-free, stationary benchmark against which both motion and redundancy can be measured.

Schuierer~\cite{Schuierer} asks how one can prove a lower bound even when
the searcher is free to choose irregular excursion lengths. Under suitable
conditions on the functions that express the cost of each stage, replacing
a sequence of positive lengths by a geometric sequence with the same
asymptotic growth rate cannot increase the worst-case ratio. This reduces
the lower-bound calculation to the choice of a growth factor. Schuierer
uses this method to obtain tight bounds for biased search on several rays.
In our setting, a further question arises at every initial distance $D$.
For how many robots does the same no-report path meet both hypothetical targets, one starting at $+D$ and the other at $-D$, by the common deadline? The pair-coverage argument in
Section~\ref{sec:lower} addresses this question.

Chrobak and Kenyon-Mathieu~\cite{chrobak2006sigact} explain how doubling
helps an online algorithm cope with an unknown distance or cost. In online
bidding, for example, the bidder pays for every bid up to and including
the first one that reaches an unknown threshold. With bids $1,2,4,\ldots$,
all earlier bids together cost less than the successful bid. In their
cow-path example, the doubling strategy alternates sides, so a target just
beyond a turning point can force a full excursion on the opposite side.
As the authors emphasize, the growth factor need not be $2$. For a single
reliable robot, our formula~\eqref{eq:hstar} gives $h_*=2$ for a stationary
target and $h_*=2(1+v)/(1-v)$ for a target moving away at speed $v$.

Randomization changes the benchmark. Kao, Reif, and Tate~\cite{KRT} gave an optimal randomized algorithm for the two-path problem, with expected performance strictly better than the deterministic optimum, and studied the more general multi-path setting. This is an expectation over the algorithm's random choices for each fixed input, rather than a worst case over those choices. Accordingly, the deterministic lower bound in this paper should not be read as a lower bound for randomized expected competitive ratios. Other refinements change the physical cost model: Demaine, Fekete, and Gal~\cite{DFG} study linear and star search when changing direction incurs a positive cost. Our model instead permits instantaneous cost-free turns; its finite initialization addresses the number of turns near time zero, not a monetary or temporal charge per turn.

\paragraph{Moving targets and the role of knowledge.}
The search-games framework of Alpern and Gal~\cite{AG} includes search for an escaping target of known speed. In the specific model where the initial distance and side are unknown and the target moves away at known speed $v<1$, the optimal single-searcher ratio is
\[
1+\frac{8(1+v)}{(1-v)^2},
\]
with normalization by the omniscient interception time $D/(1-v)$. Coleman, Kranakis, Krizanc, and Morales-Ponce~\cite{CKKM} identify this known-speed case with the earlier Alpern--Gal result and systematically examine four combinations of knowledge of the initial distance and speed. They distinguish targets moving away from the origin from targets moving toward it, obtaining algorithms and bounds for both directions of motion. Here ``known distance'' means knowledge of the absolute initial distance; it does not reveal the initial side. 

Coleman, Ivanov, Kranakis, Krizanc, and Morales-Ponce~\cite{CIKKM24} derive improved upper and lower bounds for an escaping target whose speed is unknown, treating known and unknown initial distance separately. Their subsequent journal treatment~\cite{CIKKM26} examines all four knowledge combinations. It gives tight bounds when the speed is known; when only the distance is known, it obtains optimality up to lower-order terms in the exponent, and it improves bounds when both parameters are unknown. These are single-searcher results. They do not directly supply a fault-tolerant multi-robot schedule, and a schedule whose expansion factor depends on $v$, such as the one used here, cannot be implemented unchanged when $v$ is unknown.


\paragraph{Stationary targets with crash or omission faults.}
The closest algorithmic predecessor is the work of Czyzowicz, Kranakis, Krizanc, Narayanan, and Opatrny~\cite{CKKNO} for a stationary target. Their faulty robots can traverse the target without detecting it, while reliable robots detect upon arrival. Thus correctness requires visits by $f+1$ \emph{distinct} robots. They construct proportional schedules, in which the robots' turning points lie on a common space--time cone and are distributed geometrically along each side. For $k\ge2f+2$, two groups moving permanently in opposite directions attain ratio $1$. For $f<k<2f+2$, their schedule attains $1+2C_\rho$, with $\rho=(2f+2-k)/k$, and they establish lower bounds including special optimal cases when $v=0$.

Kupavskii and Welzl~\cite{KW} complete the stationary analysis by proving that this ratio is optimal throughout the nontrivial regime. Their reduction observes that, if each of $+D$ and $-D$ is visited by $f+1$ robots, at least $s=2f+2-k$ robots visit both. They encode such pair coverage by intervals and use a multiplicative potential to force the lower bound. This is stronger than merely selecting one surviving robot and applying a single-searcher lower bound, because it accounts for the overlap of the robots' responsibilities at every distance.

\paragraph{Byzantine faults.}
Czyzowicz, Georgiou, Kranakis, Krizanc, Narayanan, Opatrny, and Shende~\cite{ByzConf,ByzJournal} allow a faulty robot both to suppress a true discovery and to announce a nonexistent target. Their wireless-communication model therefore requires sufficient verification of discovery, rather than simply the first truthful report. They develop group-based algorithms, conflict-resolution procedures, and lower bounds depending on the density of faulty robots. In their stationary verified-discovery model, search is impossible when $k\le2f$, while $k\ge4f+2$ permits ratio $1$ by sending groups of at least $2f+1$ in opposite directions. These thresholds differ from the omission-fault thresholds precisely because false positives require verification.

Omission faults form a restricted class of Byzantine behavior, so the crash-fault lower bounds of Kupavskii and Welzl also give lower bounds for the corresponding Byzantine problem~\cite{KW}. The implication does not run in the opposite direction for algorithms: a schedule guaranteeing one reliable encounter need not enable the other robots to recognize which report is truthful. Likewise, for a moving target, verification concerns a reported trajectory and its time stamps, not just repeated visits to a fixed physical point. The present paper does not claim an optimal Byzantine algorithm or transfer the stationary Byzantine upper bounds to the mobile setting.


\subsection{Outline of the results}
Section~\ref{sec:algorithm} gives an explicit proportional schedule with a finite initialization and proves that its ratio is at most
\[
R_* = 1+2\frac{(1+\rho)^{1+\rho}}{\rho^\rho}
\frac{(1+v)^\rho}{(1-v)^{1+\rho}} ,
\]
when $2f+2 > k$, where $\rho = \frac{2f+2}{k} - 1$, and $1$ when $2f+2\le k$. Section~\ref{sec:lower} proves the matching lower bound. It first reduces fault tolerance to coverage by distinct robots, then derives a weighted recurrence directly from arbitrary excursions, and finally proves an interval-cover impossibility theorem. Thus the motion of the target changes the static excess ratio by the exact factor
\begin{equation}\label{eq:staticrelation}
\CR_{\mathrm{det}}^{k,f}(v)-1
=\bigl(\CR_{\mathrm{det}}^{k,f}(0)-1\bigr)
\frac{(1+v)^\rho}{(1-v)^{1+\rho}}
\qquad(s>0).
\end{equation}
The stationary results are those of~\cite{CKKNO,KW}; the moving-target arguments are given in full below. Section~\ref{sec:conclusion} summarizes the result and the questions left open. 

\section{Algorithm and proof of correctness}\label{sec:algorithm}
We begin with the fault-tolerance principle used by the construction. For any prescribed family of trajectories, it suffices to guarantee that every hypothetical target trajectory is intercepted by $m=f+1$ distinct robots by the claimed deadline. At least one of those robots is reliable. Repeated interceptions by the same robot do not count as additional redundancy.

\begin{theorem}[Upper bound]\label{thm:upper}
For every $0\le f<k$ and known $0\le v<1$, there is a deterministic algorithm, using no communication and only unit-speed motion, such that
\[
\CR_A^{k,f}(v)\le
\begin{cases}
1,&k\ge2f+2,\\[2pt]
\displaystyle 1+2C_\rho\frac{(1+v)^\rho}{(1-v)^{1+\rho}},&f<k<2f+2,
\end{cases}
\]
where $\rho=(2f+2-k)/k$ and $C_\rho=(1+\rho)^{1+\rho}/\rho^\rho$ in the second case. Here the ratio compares the worst-case first reliable interception time with $D/(1-v)$ for a target initially at distance $D$. The algorithm has finitely many turns in every bounded time interval.
\end{theorem}

\subsection{The easy regime}
If $k\ge2m$, assign $m=f+1$ robots to move forever to the right and $m$ to move forever to the left. Any remaining robots may be assigned arbitrarily. The group on the target's side contains a reliable robot, which intercepts at time $D/(1-v)$. Hence the ratio is $1$, and no algorithm can improve it by~\eqref{eq:opt}.

\subsection{A family of proportional schedules}

Suppose $m=f+1\le k<2m$. We want each target to be within reach of
$m$ different robots without making the last of them travel much farther
than the first. We first design the motion of one robot. We then choose
the starting distances of all $k$ robots so that their turns on each side
occur in cyclic order.

First we determine how long one crossing takes.
Choose a factor $h>1$ for now. After a turn at $+a$, the robot heads
to $-ha$, then to $+h^2a$, and so on. We want the time of each turn
to be proportional to its distance from the origin. Write $\beta$ for
the constant of proportionality. To go from $+a$ to $-ha$, the robot
travels $a$ units back to the origin and another $ha$ units to the left.
At speed $1$ this takes $(h+1)a$ units of time. The proposed turning
times allow exactly $\beta ha-\beta a=\beta(h-1)a$ units. Equating the
two yields $(h+1)a = \beta(h-1)a$ and cancelling out $a>0$ gives
\[
\beta=\frac{h+1}{h-1}=1+\frac{2}{h-1}>1.
\]
The same calculation applies in the reverse direction. Thus once we
reach the first scheduled turn on time, every subsequent turn will also
be on time. In a space--time diagram, the two
rays $t=\beta|x|$ form what we call the \emph{cone}. Only the scheduled
turns have to lie on these rays.

Next we determine which initial target distances a crossing can cover.
Consider a crossing that ends on the target's side at distance $a$.
By time $\beta a$ the target has moved an additional $v\beta a$ away
from the origin. The robot starts the crossing on the opposite side
and closes the gap at rate $1-v>0$. Hence it catches the target by
the turn exactly when
\[
D+v\beta a\le a,\qquad\text{or equivalently}\qquad D\le (1-v\beta)a.
\]
Thus the largest initial distance covered is $\eta a$, where
\begin{equation}\label{eq:eta}
\eta=1-v\beta
=\frac{h-1-v(h+1)}{h-1}
=\frac{(1-v)(h-q)}{h-1},\qquad q=\frac{1+v}{1-v}.
\end{equation}
If $\eta\le0$, even arbitrarily large turns cannot cover a positive
initial distance. We therefore take $h>q$, which gives $0<\eta\le1$.
For $v=0$ this simply requires $h>1$.

We now choose the spacing between the robots on each ray of the cone.
One robot returns to the same side after two crossings, so its successive
turning distances on that side differ by a factor $h^2$. Between two
consecutive positive turns of robot~$0$, we want one positive turn
from each of the other $k-1$ robots. This divides the range from $a_0$
to $h^2a_0$ into $k$ multiplicative steps. If every step has factor $r$,
then $a_0r^k=h^2a_0$, so $r=h^{2/k}>1$. For instance, with three robots
the first four positive turns have distances
\[
\underbrace{a_0}_{\text{robot 0}},\quad
\underbrace{a_0r}_{\text{robot 1}},\quad
\underbrace{a_0r^2}_{\text{robot 2}},\quad
\underbrace{a_0r^3=h^2a_0}_{\text{robot 0 again}}.
\]
Multiplying the entire list by $h$ gives the magnitudes of the scheduled
negative turns in the same order. Since $\eta$ is common to all robots,
the initial distances covered grow by the same factor $r$ on either side.
For reference, the three parameters are
\begin{equation}\label{eq:coneparams}
\beta=\frac{h+1}{h-1},\qquad r=h^{2/k},\qquad \eta=1-v\beta.
\end{equation}

\paragraph{Choosing the initial scale.}
The spacing determines $a_j=a_0r^j$ but leaves $a_0$ free.
We choose it so that every robot completes its first scheduled negative
turn by time $1/2$. This is a convenient choice of scale. No unit-speed
robot can meet a target with $D\ge1$ that early. The latest such turn
belongs to robot $k-1$, since $r>1$, and occurs at time
$\beta h a_{k-1}=\beta h a_0r^{k-1}$. Setting this time equal to $1/2$
gives
\begin{equation}\label{eq:initial}
a_0=\frac{1}{2\beta h r^{k-1}},\qquad a_j=a_0r^j\quad(0\le j<k).
\end{equation}

\begin{figure}[htbp]
\centering
\begin{tikzpicture}[x=1.85cm,y=1.75cm,>=Latex,font=\small]
\draw[->] (-2.35,0)--(2.65,0) node[right] {$x$};
\draw[->] (0,-.1)--(0,3.35) node[above] {$t$};
\draw[dashed,gray] (0,0)--(2.3,3.22) node[right] {$t=\beta x$};
\draw[dashed,gray] (0,0)--(-2.3,3.22) node[left] {$t=-\beta x$};
\draw[very thick,blue!65!black] (0,0)--(-.011905,.011905)--(.059524,.083333)--(-.357143,.5)--(1.464286,2.321429);
\draw[thick,dotted,blue!65!black] (1.464286,2.321429)--(2.142857,3);
\foreach \x/\y in {.059524/.083333,-.357143/.5,2.142857/3}{\fill[blue!65!black] (\x,\y) circle(1.8pt);}
\draw[thick,orange!85!black] (1,0)--(1.64,3.2) node[above left] {$x=1+t/5$};
\fill[orange!85!black] (1.464286,2.321429) circle(2.6pt);
\draw[<-] (1.55,2.29)--(1.95,2.05) node[right] {interception};
\node[anchor=east] at (-.45,.45) {$(-5/14,1/2)$};
\node[below] at (1,0) {$D=1$};
\end{tikzpicture}
\caption{The last robot in the initial ordering has $a_{k-1}=1/(\,2\beta h\,)=5/84$
for $h=6$ and $\beta=7/5$. From $-5/14$ at time $1/2$ it moves right
along $x=t-6/7$. Solving $t-6/7=1+t/5$ gives interception at time
$65/28$, before the scheduled turn at time $3$ (dotted continuation).
The short initial detour is barely visible at this scale.}\label{fig:cone}
\end{figure}
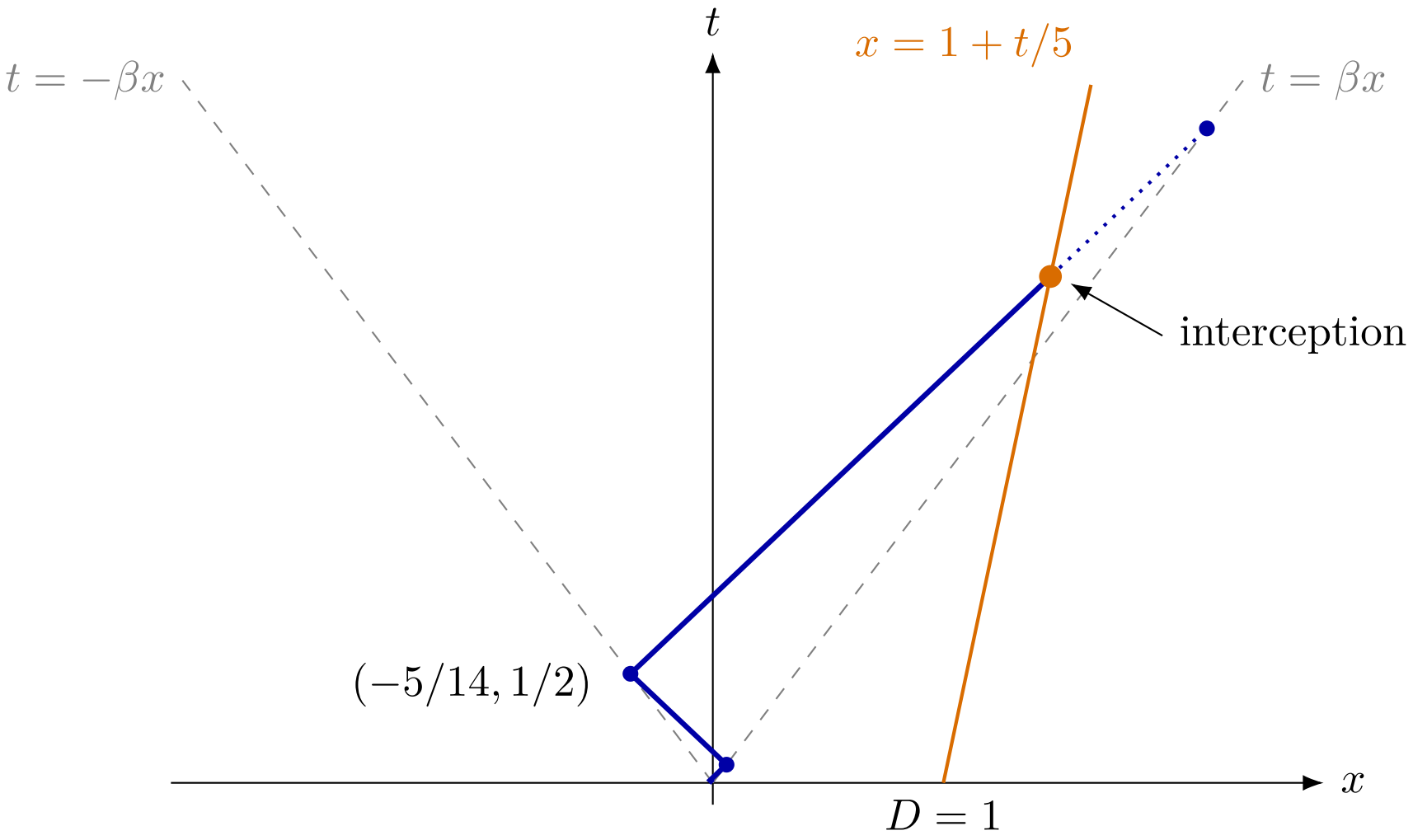

Figure~\ref{fig:cone} shows the resulting motion for robot $k-1$
when $h=6$. We next explain how to reach the first scheduled turn.

\paragraph{Reaching the first turn at unit speed.}
A direct trip from the origin to $+a_j$ would take only $a_j$ units
of time, leaving $(\beta-1)a_j$ units to fill. We use a short trip to
the left and back so that the robot arrives at $+a_j$ moving right,
ready to reverse direction. Going to $-b_j$ and returning to the origin
costs $2b_j$, so we set
\begin{equation}\label{eq:initb}
2b_j=(\beta-1)a_j,\qquad b_j=\frac{\beta-1}{2}a_j.
\end{equation}
The robot turns once at $-b_j$ and continues through the origin to
$+a_j$ without stopping. It arrives at time $b_j+(b_j+a_j)=\beta a_j$.
The preparatory turn at $-b_j$ is outside the sequence of scheduled turns.

To check the size of this detour, use $r^j\le r^{k-1}$ in
\eqref{eq:initial} and substitute the resulting bound in~\eqref{eq:initb}.
This gives
\[
0<a_j\le\frac{1}{2\beta h}<\frac12,\qquad
0<b_j\le\frac{\beta-1}{4\beta h}<\frac14,
\]
because $h,\beta>1$ and $(\beta-1)/\beta<1$. Throughout initialization
the robot stays in $[-b_j,a_j]\subset(-1,1)$, whereas the target always
satisfies $|z_{\sigma,D}(t)|=D+vt\ge1$. Their positions therefore cannot
coincide during initialization.

\paragraph{Checking the complete schedule.}
Starting with the turn at $+a_j$, the rule for the next position is to
multiply the current position by $-h$. Thus the positions and times are
\begin{align}
x_{j,n}&=(-1)^n a_jh^n,\qquad n=0,1,2,\ldots,\label{eq:turns}\\
t_{j,n}&=\beta a_jh^n.\label{eq:turntimes}
\end{align}
Consecutive positions have opposite signs, so their distances from the
origin add. Subtracting the corresponding times gives
\begin{align*}
|x_{j,n+1}-x_{j,n}|&=a_jh^{n+1}+a_jh^n=a_jh^n(h+1),\\
t_{j,n+1}-t_{j,n}&=\beta a_jh^n(h-1)=a_jh^n(h+1).
\end{align*}
The last equality uses $\beta(h-1)=h+1$. Thus every leg takes exactly
the time available at speed $1$. Since $h>1$, the turning times tend
to infinity, so only finitely many turns occur in any bounded time interval.

Algorithm~\ref{alg:search} uses the optimal expansion factor derived in~\eqref{eq:hstar} for the case $k<2m$.

\begin{center}
\begin{minipage}{\linewidth}
\hrule\medskip
\refstepcounter{algorithm}\textbf{Algorithm \thealgorithm. Proportional search by robot $j$ ($0\le j<k$)}\label{alg:search}
\small
\begin{enumerate}[leftmargin=2em,itemsep=2pt,topsep=6pt]
\itemsep=-\parsep
\item Set $m\gets f+1$.
\item If $k\ge2m$, move at speed $1$ to the right for $j<m$ and to the left otherwise. Continue until interception, then report and stop. If $k<2m$, proceed to Step~3.
\item Set $\rho\gets(2m-k)/k$, $q\gets(1+v)/(1-v)$, and $h\gets q(1+\rho)/\rho$.
\item Set $\beta\gets(h+1)/(h-1)$ and $r\gets h^{2/k}$.
\item Set $a\gets r^j/(2\beta h r^{k-1})$ and $b\gets(\beta-1)a/2$.
\item Move at speed $1$ to $-b$, then to $+a$. Set $p\gets a$.
\item Repeat: set $p\gets-hp$ and move at speed $1$ to position $p$. Detect throughout every leg; on interception, report and stop.
\end{enumerate}
\medskip\hrule
\end{minipage}
\end{center}

\subsection{Interception times and distinct-robot coverage}
We first analyze one leg of one robot's motion. Recall that $D\ge1$ is the target's \emph{initial} distance from the origin and $v$ is its known outward speed. In the next lemma, $a$ is the distance of the \emph{upcoming turn}, so it need not equal $D$. The cone parameter $\beta=(h+1)/(h-1)$ means that the robot reaches this turn at time $\beta a$. The preceding turn is on the opposite side at distance $a/h$. This calculation tells us exactly which initial distances a leg can handle.

\begin{lemma}[Interception on a scheduled leg]\label{lem:intercept}
Let $h>(1+v)/(1-v)$, $\beta=(h+1)/(h-1)$, and $\eta=1-v\beta$. Consider a unit-speed leg from a turn on the opposite side at distance $a/h$ and time $\beta a/h$ to a turn on the target's side at distance $a>0$ and time $\beta a$. The target of initial distance $D$ is intercepted on this leg if and only if $D\le\eta a$. Its interception time is then
\begin{equation}\label{eq:hit}
t=\frac{D+(\beta-1)a}{1-v}.
\end{equation}
\end{lemma}
\begin{proof}
By reflection we may assume that the target starts at $+D$. Let $t$
denote time measured from the start of the search, when all robots leave
the origin. On the leg under consideration, $\beta a/h\le t\le\beta a$.
The robot starts this leg at position $-a/h$ at time $\beta a/h$.
Thus by time $t$ it has spent only $t-\beta a/h$ time units on this leg.
Since it moves to the right at speed $1$, we add this elapsed time to
its starting position to obtain
\[
x(t)=-\frac{a}{h}+\left(t-\frac{\beta a}{h}\right)
    =t-\frac{\beta+1}{h}a
    =t-(\beta-1)a.
\]
The last equality follows from $\beta=(h+1)/(h-1)$, which gives
$(\beta+1)/h=2/(h-1)=\beta-1$.

The target has been moving since time $0$, so its position at the same
time $t$ is $D+vt$. At the start of the leg the robot is strictly behind
the target, and the gap decreases at rate $1-v>0$. Hence they meet on
this leg exactly when the robot has caught up by time $\beta a$, or
equivalently when $a\ge D+v\beta a$. This is $D\le\eta a$.
In that case the unique meeting time satisfies
\[
t-(\beta-1)a=D+vt,\qquad\text{so}\qquad
(1-v)t=D+(\beta-1)a,
\]
which gives~\eqref{eq:hit}.
\end{proof}

\begin{figure}[htbp]
\centering
\begin{tikzpicture}[x=1.5cm,y=1cm,font=\small,>=Latex]
\draw[->] (-.35,0)--(6.6,0) node[right] {index};
\foreach \i/\robot in {0/0,1/1,2/2,3/0,4/1,5/2,6/0}{
 \fill[blue!65!black] (\i,0) circle(2pt);
 \node[above] at (\i,.1) {$a_0r^{\i}$};
 \node[below] at (\i,-.12) {robot \robot};
}
\draw[<->,orange!85!black,thick] (0,1)--(3,1) node[midway,above] {same robot: multiply by $r^3=h^2$};
\draw[<->] (3,-.95)--(4,-.95) node[midway,below] {$\times r$};
\end{tikzpicture}
\caption{The positive turning-distance sequence for $k=3$. The horizontal axis is the exponent (index), so equal spacing here does \emph{not} mean equal physical distances. Robot labels repeat as $0,1,2,0,1,2,\ldots$. Multiply every displayed distance by $h$ to obtain the negative turning magnitudes. This sequence is distinct from the space--time cone in Figure~\ref{fig:cone}.}\label{fig:grids}
\end{figure}
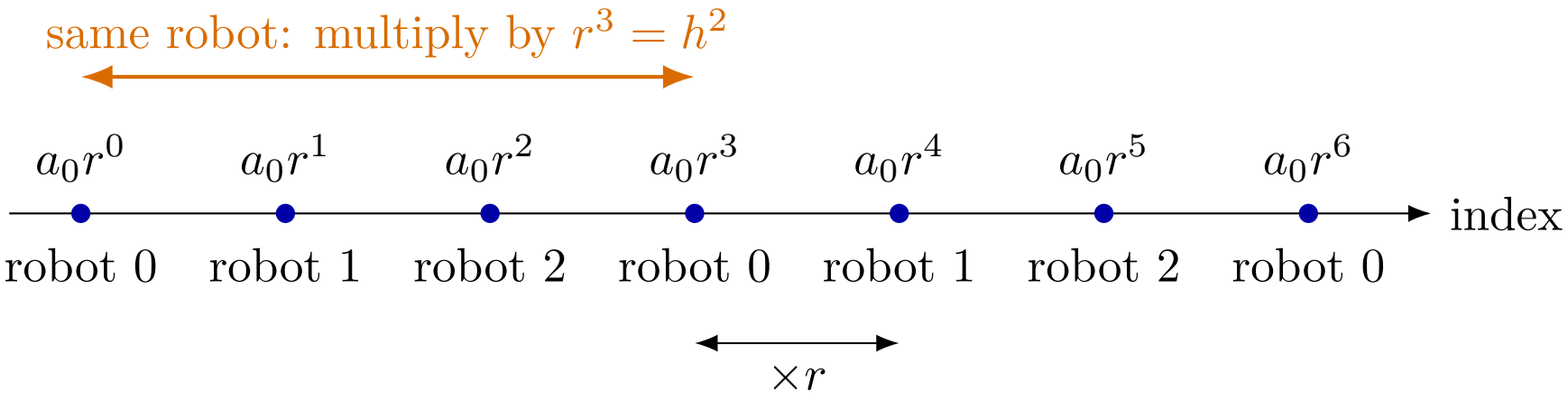

The next issue is fault tolerance: we need several \emph{different robots}, not several visits by one robot. To see which robot makes each turn, list the scheduled turning distances on each side in increasing order, excluding the preparatory turns at $-b_j$. These two lists are geometric sequences. 
Figure~\ref{fig:cone} shows motion in space--time; Figure~\ref{fig:grids} below instead shows these ordered lists of distances.

\begin{lemma}[Interleaving the turning distances]\label{lem:grid}
Let $k$ be the number of robots, $h>1$ their expansion factor, $r=h^{2/k}$ the staggering factor, and $a_j=a_0r^j$ the first positive turn of robot $j$, where $0\le j<k$. For the turns $(-1)^n a_jh^n$, the positive turning distances, ordered increasingly over all robots, are
\[
a_0r^\ell,\qquad \ell=0,1,2,\ldots,
\]
and the negative cone turning magnitudes are
\[
ha_0r^\ell,\qquad \ell=0,1,2,\ldots.
\]
On either side, the point with index $\ell$ belongs to robot $\ell\bmod k$, the remainder after division by $k$. Consequently, any $m\le k$ consecutive turning points on one side belong to distinct robots.
\end{lemma}
\begin{proof}
Positive turns of robot $j$ have magnitudes $a_jh^{2n}=a_0r^{j+kn}$ because $r^k=h^2$. Every nonnegative integer has a unique expression $j+kn$ with $0\le j<k$. Negative turns have an additional factor $h$. The order of the robots follows from the remainder $j$ upon division by $k$.
\end{proof}

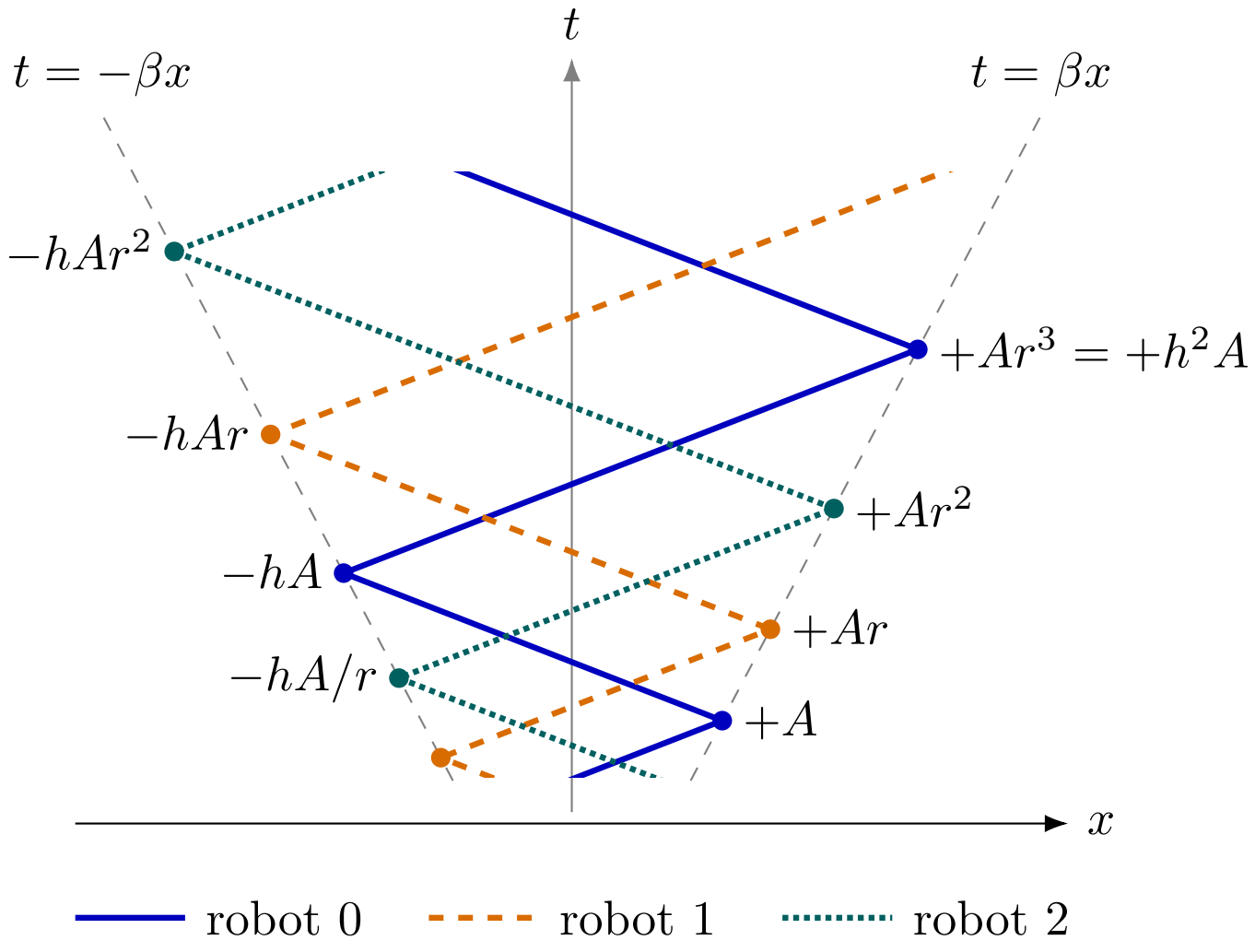
\begin{figure}[htbp]
\centering
\begin{tikzpicture}[x=1.08cm,y=2.05cm,font=\small,>=Latex,
  rob0/.style={blue!75!black,very thick},
  rob1/.style={orange!85!black,very thick,dashed},
  rob2/.style={teal!75!black,very thick,densely dotted}]
\def\spacing{1.32}
\pgfmathsetmacro{\growth}{\spacing^1.5}
\draw[->,gray] (0,.68)--(0,3.32) node[above,black] {$t$};
\draw[gray,dashed] (-.79,.79)--(-3.12,3.12) node[above,black] {$t=-\beta x$};
\draw[gray,dashed] (.79,.79)--(3.12,3.12) node[above,black] {$t=\beta x$};
\begin{scope}
\clip (-3.2,.8) rectangle (3.2,2.92);
\foreach \j in {0,1,2}{
 \pgfmathsetmacro{\uval}{\spacing^\j}
 \pgfmathsetmacro{\wval}{\uval*\growth}
 \pgfmathsetmacro{\zval}{\wval*\growth}
 \draw[rob\j] ({\uval/\growth^2},{\uval/\growth^2})
 --({-\uval/\growth},{\uval/\growth})--(\uval,\uval)
 --(-\wval,\wval)--(\zval,\zval)--({-\zval*\growth},{\zval*\growth});
}
\end{scope}
\foreach \j/\lab/\neg in {0/A/hA,1/Ar/hAr,2/Ar^2/hAr^2}{
 \pgfmathsetmacro{\uval}{\spacing^\j}
 \pgfmathsetmacro{\wval}{\uval*\growth}
 \fill[rob\j] (\uval,\uval) circle(2pt) node[right,black] {$+\lab$};
 \fill[rob\j] (-\wval,\wval) circle(2pt) node[left,black] {$-\neg$};
}
\pgfmathsetmacro{\lastpos}{\growth^2}
\fill[rob0] (\lastpos,\lastpos) circle(2pt) node[right,black] {$+Ar^3=+h^2A$};
\pgfmathsetmacro{\priorone}{\spacing/\growth}
\fill[rob1] (-\priorone,\priorone) circle(2pt);
\pgfmathsetmacro{\prevneg}{\spacing^2/\growth}
\fill[rob2] (-\prevneg,\prevneg) circle(2pt) node[left,black] {$-hA/r$};
\draw[->] (-3.3,.64)--(3.3,.64) node[right] {$x$};
\foreach \j/\xx in {0/-3.3,1/-.95,2/1.4}{
 \draw[rob\j] (\xx,.31)--++(.73,0) node[right,black] {robot \j};
}
\end{tikzpicture}
\caption{Scheduled motion for $k=3$ after initialization, with $r=h^{2/3}$.
Here $A=a_0r^{3n}$ is any positive turn of robot~$0$ with $n\ge1$.
Time increases upward. Labels give positions, so a dot at $x$ represents
the turn $(x,\beta|x|)$. The lowest filled circle on the left marks the preceding turn of robot~$1$ at $-hA/r^2$. Where two paths cross
inside the cone, both robots continue straight ahead.}
\label{fig:threepaths}
\end{figure}

Figure~\ref{fig:threepaths} shows how the two lists arise from the
same three trajectories. Follow robot~$0$ from $+A$ to $-hA$ and back
to $+h^2A$. Between its two positive turns, robots~$1$ and~$2$ turn
on the right at $Ar$ and $Ar^2$. Reading up the left ray starting at
$-hA$ gives the same order of robots.

We now combine the interception calculation with the interleaving of
turns by different robots. On the target's side we select the first $m=f+1$ turns
large enough to intercept it. Their spacing bounds the time by which
at least one reliable robot must have intercepted the target.

\begin{lemma}[Ratio for a fixed expansion factor]\label{lem:fixedh}
Suppose $f<k<2f+2$, and set $m=f+1$, $\rho=(2m-k)/k$, and $q=(1+v)/(1-v)$. For any $h>q$, the proportional schedule with $\beta=(h+1)/(h-1)$ and $r=h^{2/k}$ has competitive ratio at most
\begin{equation}\label{eq:Rh}
R(h)=1+\frac{2}{1-v}\frac{h^{1+\rho}}{h-q}.
\end{equation}
\end{lemma}
\begin{proof}
Fix a target at initial distance $D\ge1$ on either side. By
Lemma~\ref{lem:intercept}, a scheduled crossing to that side can
intercept the target exactly when its final distance $a$ satisfies
$a\ge D/\eta$, since $\eta=1-v\beta>0$.

Read the list in Lemma~\ref{lem:grid} for the target's side, using
absolute values on the left. The list grows without bound because
$r>1$. Write $a_{\min}$ for its first entry at least $D/\eta$.
This entry has a predecessor. Indeed, by~\eqref{eq:initial}, the first
positive and negative scheduled turns of every robot satisfy
\[
\eta a_j<\eta ha_j\le\frac{\eta}{2\beta}<1\le D.
\]
Thus all qualifying turns occur after initialization and have the
preceding opposite turn required by Lemma~\ref{lem:intercept}.

We need $m$ distinct robots because as many as $m-1$ may be faulty.
Select $m$ consecutive entries starting with $a_{\min}$. Numbering them
from $1$ to $m$, entry $i$ is $a_{\min}r^{i-1}$. Since $r>1$, the largest
selected distance is the last one,
\[
a_{\max}=a_{\min}r^{m-1}.
\]
In particular, if $m=1$ the two distances coincide. To bound this
maximum in terms of $D$, let $a_-=a_{\min}/r$ be the entry immediately
before $a_{\min}$. By the choice of $a_{\min}$,
\[
a_-<D/\eta\le a_{\min}=ra_-.
\]
There is one step from $a_-$ to $a_{\min}$ and another $m-1$ steps to
$a_{\max}$. Consequently,
\[
a_{\max}=r^m a_-<r^m\frac{D}{\eta}.
\]
The selected turns belong to $m$ distinct robots by Lemma~\ref{lem:grid}. Each robot intercepts the hypothetical target on the corresponding leg by Lemma~\ref{lem:intercept}. Since $\beta>1$, the time in~\eqref{eq:hit} increases with $a$.
Even if the first $m-1$ selected robots are faulty, at least one reliable
robot therefore intercepts by time
\[
\frac{D+(\beta-1)a_{\max}}{1-v}.
\]
Dividing by $D/(1-v)$ gives an upper bound $1+(\beta-1)r^m/\eta$. Now $r^m=h^{2m/k}=h^{1+\rho}$, $\beta-1=2/(h-1)$, and~\eqref{eq:eta} imply~\eqref{eq:Rh}. If faulty robots stop or fail to execute their scheduled legs, the argument still holds: at least one selected robot is reliable. It follows its prescribed path until it intercepts the target, possibly even before the selected leg.
\end{proof}

\subsection{Optimizing the schedule}
It remains to choose how quickly each robot expands its excursions. A value of $h$ too close to $q$ leaves little margin for catching the moving target; a very large value leaves large gaps between the robots' turning distances. The next calculation balances these two effects.
\begin{proof}[Proof of Theorem~\ref{thm:upper}]
Recall that $k$ is the number of robots, at most $f$ are faulty, and the target moves outward at known speed $v<1$. The parameters used in this calculation are
\[
\begin{aligned}
m&=f+1 &&\text{(required number of distinct encounters)},\\
\rho&=\frac{2m-k}{k} &&\text{(overlap fraction, when $k<2m$)},\\
q&=\frac{1+v}{1-v} &&\text{(speed-dependent threshold for $h$)},\\
\beta&=\frac{h+1}{h-1},\quad r=h^{2/k}
&&\text{(cone parameter and staggering factor)}.
\end{aligned}
\]
If $k\ge2m$, the two permanent outward groups give ratio $1$. Otherwise $0<\rho\le1$, and Lemma~\ref{lem:fixedh} bounds the ratio by
\[
R(h)=1+\frac{2}{1-v}\frac{h^{1+\rho}}{h-q},\qquad h>q.
\]
The initial target distance $D$ has disappeared because we divided interception time by $D/(1-v)$ and bounded the result uniformly in $D$. We therefore minimize $h^{1+\rho}/(h-q)$ for $h>q$. Its logarithmic derivative is
\[
\frac{1+\rho}{h}-\frac{1}{h-q}
=\frac{\rho h-(1+\rho)q}{h(h-q)}.
\]
It is negative for $q<h<q(1+\rho)/\rho$ and positive for larger $h$. Thus the unique minimizer is
\begin{equation}\label{eq:hstar}
h_*=q\frac{1+\rho}{\rho}.
\end{equation}
Since $h_*-q=q/\rho$, substitution in~\eqref{eq:Rh} gives
\[
R(h_*)=1+\frac{2}{1-v}q^\rho\frac{(1+\rho)^{1+\rho}}{\rho^\rho}=R_*.
\]
Algorithm~\ref{alg:search} uses this value of $h$. Its finite initialization and geometrically increasing turning times prove the remaining assertions. This completes the proof of Theorem~\ref{thm:upper}.
\end{proof}

\section{Matching lower bound}\label{sec:lower}
Our goal is to prove that no deterministic algorithm can improve the ratio just achieved. The main theorem is the following. 
\begin{theorem}[Lower bound]\label{thm:lower}
Let $k$ robots of speed at most $1$ start at the origin, let at most $f<k$ have undetectable target-detection faults, and let a target start at unknown position $\pm D$, $D\ge1$, moving away at known speed $0\le v<1$. Every deterministic algorithm has competitive ratio at least $1$, using benchmark $D/(1-v)$. If $f<k<2f+2$ then
\begin{equation}\label{eq:lower}
\CR_A^{k,f}(v)\ge 1+\frac{2}{1-v}q^\rho C_\rho ,
\end{equation}
where
\(
\rho=\frac{2f+2-k}{k},~ q=\frac{1+v}{1-v},~ C_\rho=\frac{(1+\rho)^{1+\rho}}{\rho^\rho}.
\)
The conclusion holds whenever every trajectory $x$ satisfies $|x(t)-x(t')|\le|t-t'|$, including trajectories with internal reversals and waiting.
\end{theorem}

To prove the lower bound we allow arbitrary robot trajectories. The proof has three steps. First, fault tolerance forces an overlap between the two sets of robots (to be defined later) required at each initial distance. Second, a robot cannot accomplish this without spending enough time away from and back to the origin. We express that restriction by intervals of initial distances. Third, a bounded bookkeeping quantity, called a potential, shows that these intervals cannot provide the required coverage if the proposed ratio is too small. Throughout this section, search still means first interception by a reliable robot. A faulty robot is allowed to move normally and suppress its discovery, so the other robots may have no way to tell that it is faulty. The details of the proof of Theorem~\ref{thm:lower} are provided in the sequel and are the main focus of Section~\ref{sec:lower}.

\subsection{From faults to pair coverage}
Fix a deterministic algorithm. Imagine watching the robots from time $0$
until some finite time $T$, with all robots following their instructions
and nobody detecting a target. This initial portion of the execution,
including all movements and ordinary messages during $[0,T]$, is called
a \emph{finite prefix}. Choose $D>\max\{1,T\}$.
At every time $t\le T$, each robot is at distance at most $t$ from the
origin, whereas the target is at distance $D+vt>T$ on either side.

If we repeat this experiment for a longer time with a more distant target,
the robots follow exactly the same paths up to time $T$. Indeed, they
know neither the distance nor the side, and the deterministic algorithm
receives the same observations up to that time. We can therefore define
$x_r(t)$ for every $t\ge0$ by taking the position of robot $r$ in any
such experiment lasting at least until $t$. We call this function the
\emph{no-report trajectory} of robot $r$. It describes how the robot
moves as long as all robots follow their instructions and no discovery
is made. We use its continuation beyond a possible discovery only to
compare different target locations.

Robot $r$ \emph{encounters} the target starting at $\sigma D$ at time $t$
if they occupy the same point at that same time, that is,
\[
x_r(t)=\sigma(D+vt).
\]
An encounter is a geometric event. A faulty robot can pass through
the target without detecting it. We count each robot only once for a given target, however many times it encounters that target. For example, if one fault is allowed, three encounters by the same robot can all go undetected. 

\begin{lemma}\label{lem:redundancy}
Suppose a deterministic algorithm guarantees first reliable interception
by time $T=CD/(1-v)$ for every initial distance $D\ge1$ and either
starting side, despite at most $f$ faulty robots. For each choice of
$D$ and $\sigma$, at least $m=f+1$ distinct robots must encounter
$\sigma(D+vt)$ on their no-report trajectories by time $T$.
\end{lemma}
\begin{proof}
Fix $D$ and $\sigma$. Consider the set of robots $r$ for which
$x_r(t)=\sigma(D+vt)$ at some $t\in[0,T]$. Suppose this set contains
at most $f$ robots. Since the no-report paths are determined in advance,
the adversary can choose precisely these robots to be faulty before
the search starts.

Place the target at $\sigma D$ and let the faulty robots follow their
instructions but miss every detection. Up to and including time $T$,
the no-report paths are consistent with this placement. Every robot
that meets the target belongs to this set and remains silent. All other
robots see no target, and ordinary messages remain unchanged.
Thus the algorithm follows these paths through time $T$ without a
reliable interception, contradicting its guarantee.
\end{proof}

For a fixed $D$, form the two sets $H_+$ and $H_-$ from the same
no-report paths, using the common deadline $T=CD/(1-v)$.
In the example $H_+=\{0,1\}$ and $H_-=\{1,2\}$, robot~$1$ meets
both hypothetical targets by time $T$, possibly at different times.
We call this property \emph{pair coverage}.

\begin{definition}[Pair coverage]
A single robot $r$ \emph{pair-covers} the initial distance $D$ by time
$T$ if there are times $t_+,t_-\in[0,T]$ such that
\[
x_r(t_+)=D+vt_+,\qquad x_r(t_-)=-D-vt_-.
\]
The pair consists of the two possible target paths. Only one target
is present in an actual search. Either encounter may come first on
the no-report path.
\end{definition}

\begin{lemma}[Required pair multiplicity]\label{lem:pair}
Suppose a deterministic algorithm has ratio at most $C$, and put $m=f+1$.
If $s=2m-k>0$, then for every $D\ge1$ at least $s$ distinct robots
pair-cover $D$ by time $CD/(1-v)$.
\end{lemma}
\begin{proof}
Fix $D\ge1$ and form $H_+$ and $H_-$ as above with $T=CD/(1-v)$.
Lemma~\ref{lem:redundancy} gives $|H_+|,|H_-|\ge m$. There are only
$k$ robots in total; hence $|H_+\cup H_-| \le k$, so
\[
|H_+\cap H_-|=|H_+|+|H_-|-|H_+\cup H_-|\ge 2m-k.
\]
The robots in the intersection are exactly those that pair-cover $D$.
\end{proof}

For the remainder of the lower-bound argument assume $k<2m$, so $s>0$. The robots in the intersection may change with $D$. What makes the
lemma useful is that each of them must cross the origin between its
two encounters. This return costs time. Lemma~\ref{lem:record} uses
that cost to bound the time of the second encounter. We then obtain
intervals of initial distances in~\eqref{eq:intervals} for each robot.
By Lemma~\ref{lem:pair}, every $D>1$ must lie in intervals supplied by
at least $s$ different robots. The rest of the proof of the lower bound shows why
this is impossible if $C$ is too small.

\subsection{A direct excursion lemma for arbitrary trajectories}
We now study one robot and ask how much time an excursion must consume. An excursion is a maximal time interval $(\alpha,\omega)$ during which the robot stays away from the origin: it leaves at time $\alpha$ and, if it returns, first returns at time $\omega$. Equivalently, this is a connected component of the set of times when its continuous position $x(t)$ is nonzero. If $\omega<\infty$, call it completed and include its endpoints when taking maxima. Every excursion starts at $x(\alpha)=0$. For a completed excursion, continuity also gives $x(\omega)=0$. The trajectory has a constant sign inside the component, but may turn or wait there.

For a completed excursion define its effective reach
\begin{equation}\label{eq:effreach}
b=\max_{\alpha\le t\le\omega}\bigl(|x(t)|-vt\bigr).
\end{equation}
The maximum exists by continuity on a compact interval. For $D>0$, this excursion encounters the target, initially at distance $D$, on its side exactly when $b\ge D$: the continuous function in~\eqref{eq:effreach} starts at $-v\alpha\le0$ and must cross $D$ if its maximum is at least $D$.

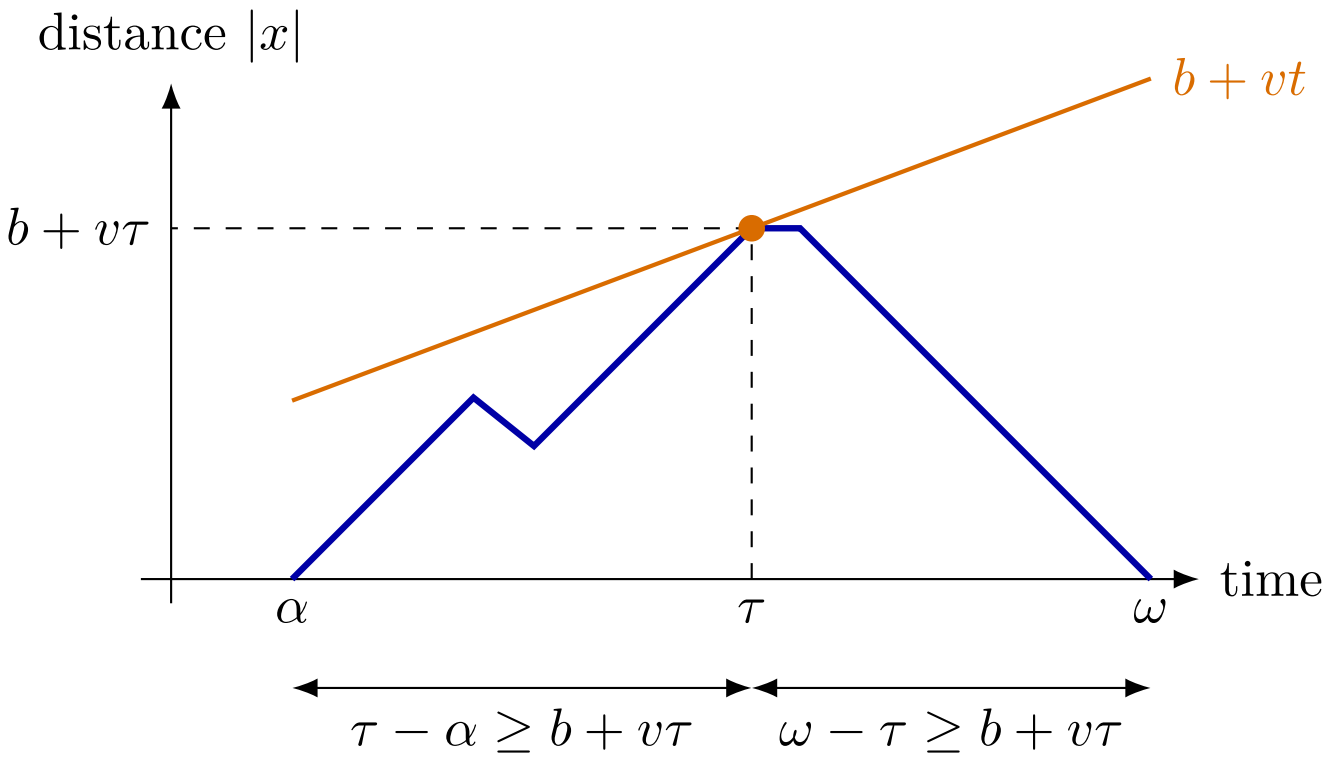
\begin{figure}[htbp]
\centering
\begin{tikzpicture}[x=.8cm,y=.8cm,font=\small,>=Latex]
\draw[->] (-.25,0)--(8.5,0) node[right] {time};
\draw[->] (0,-.2)--(0,4.1) node[above] {distance $|x|$};
\draw[very thick,blue!65!black] (1,0)--(2.5,1.5)--(3,1.1)--(4.8,2.9)--(5.2,2.9)--(8.1,0);
\draw[thick,orange!85!black] 
(1,1.475)--(8.1,4.1375) node[right] {$b+vt$};
\draw[dashed] (4.8,0)--(4.8,2.9)--(0,2.9);
\fill[orange!85!black] (4.8,2.9) circle(2.5pt);
\node[below] at (1,0) {$\alpha$};\node[below] at (4.8,0) {$\tau$};\node[below] at (8.1,0) {$\omega$};
\node[left] at (0,2.9) {$b+v\tau$};
\draw[<->] (1,-.9)--(4.8,-.9) node[midway,below] {$\tau-\alpha\ge b+v\tau$};
\draw[<->] (4.8,-.9)--(8.1,-.9) node[midway,below] {$\omega-\tau\ge b+v\tau$};
\end{tikzpicture}
\caption{A completed excursion with internal turns and waiting. At time $\tau$ the effective reach $|x(\tau)|-v\tau$ is maximal and equals $b$. The orange line has $b=1.1$ and $v=3/8$, so at $\tau=4.8$ its height is $1.1+(3/8)\cdot4.8=2.9$. The blue path stays on or below this line throughout the excursion. Reaching the marked height and returning both cost at least that height in time.}\label{fig:excursion}
\end{figure}

The number $b$ is measured in \emph{initial target distance}, not the robot's greatest physical distance. For example, being at position $7$ at time $8$ when $v=1/2$ corresponds to initial distance $7-(1/2)8=3$. When $v>0$, a later visit to the same position gives a smaller value of $|x(t)|-vt$. For $v=0$ this value is independent of the visit time. The next lemma quantifies the time needed to reach effective distance $b$ and then return; Figure~\ref{fig:excursion} illustrates the two travel-time inequalities.

\begin{lemma}[Weighted excursion inequality]\label{lem:excursion}
Let $x(t)$ be a trajectory of speed at most $1$ that leaves the origin at time $\alpha$ and returns at time $\omega<\infty$. Set $b=\max_{\alpha\le t\le\omega}(|x(t)|-vt)>0$, where $v$ is the target speed, and set $q=(1+v)/(1-v)$. Then
\begin{equation}\label{eq:weightedexc}
\frac{1-v}{2}\omega\ge q\frac{1-v}{2}\alpha+b.
\end{equation}
\end{lemma}
\begin{proof}
Let $\tau$ attain the maximum in~\eqref{eq:effreach}, i.e., $|x(\tau)|=b+v\tau$. The time required to reach that position from the origin gives
\[
\tau-\alpha\ge |x(\tau)|=b+v\tau,
\qquad (1-v)\tau\ge\alpha+b.
\]
The time required to return gives
\[
\omega-\tau\ge |x(\tau)|=b+v\tau,
\qquad \omega\ge(1+v)\tau+b.
\]
Combining these inequalities yields
\[
(1-v)\omega\ge(1+v)(\alpha+b)+(1-v)b=(1+v)\alpha+2b=q(1-v)\alpha+2b,
\]
which is~\eqref{eq:weightedexc} after division by $2$.
\end{proof}

The inequality may also be read, in equivalent form, as
\[
\omega\ge q\alpha+\frac{2b}{1-v}.
\]
For fixed $b$, delaying departure by $\Delta$ raises the earliest possible return time by $q\Delta$. When $v=0$, this reduces to the familiar excursion bound $\omega\ge\alpha+2b$. No simplification of the robot's path was used.

\subsection{Record excursions and feasible intervals for a single robot}

Our next goal is to organize the distances that a single robot might pair-cover before the required deadlines. Keep a running maximum of the effective reaches of its completed excursions, using excursions on both sides. Retain an excursion only if it increases that maximum to a value greater than $1$. We call these the record excursions.

More explicitly, the first retained excursion is the first completed excursion whose effective reach exceeds $1$; denote its reach by $b_1$. Thus $b_1>1$. After retaining a record with reach $b_i$, ignore every subsequent excursion whose effective reach is at most $b_i$. The next retained excursion, if one exists, must exceed this running maximum, so its reach satisfies $b_{i+1}>b_i$. Repeating this selection gives
\[
1<b_1<b_2<\cdots,
\]
where the sequence may be finite or empty. The strict increase follows from the selection rule; intervening discarded excursions may have smaller or equal reaches. For example, effective reaches $2,3/2,2,4,3$ give just the records $2,4$.

Write $\alpha_i,\omega_i$ for the departure and return times of the corresponding record excursions and set
\begin{equation}\label{eq:recordloads}
L_i=\frac{1-v}{2}\omega_i,\qquad L_0=0,\qquad b_0=1.
\end{equation}
Excursions with reach greater than $1$ have physical amplitude greater than $1$ and duration greater than $2$. Thus only finitely many occur in any bounded time interval, and this chronological enumeration is well defined even if the original trajectory has infinitely many small oscillations.

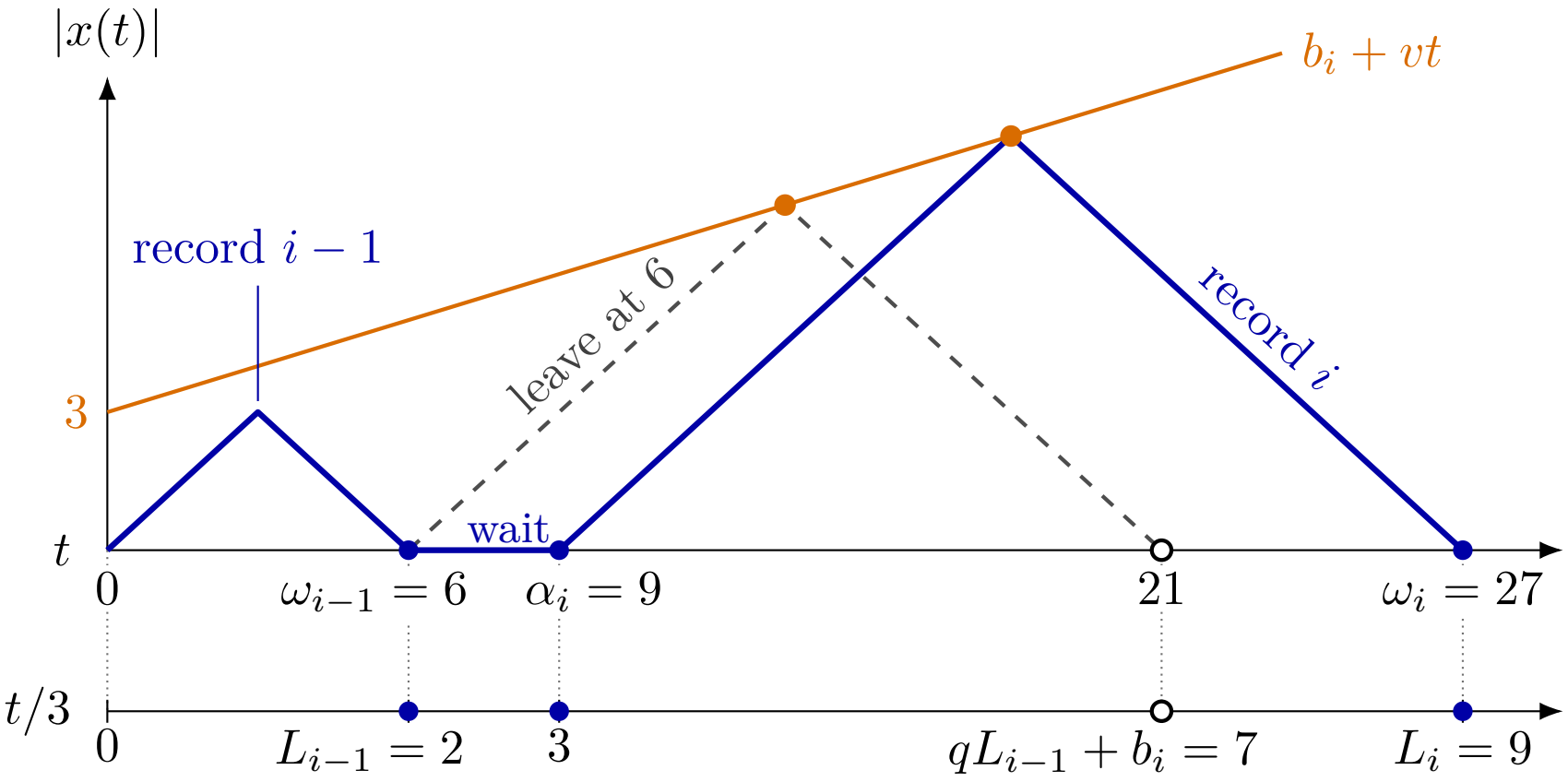
\begin{figure}[!ht]
\centering
\begin{tikzpicture}[x=.36cm,y=.33cm,>=Latex,font=\small,
    actual/.style={very thick,blue!65!black,line join=round},
    earliest/.style={thick,dashed,black!70},
    target/.style={thick,orange!85!black},
    guide/.style={thin,densely dotted,black!55},
    reading/.style={fill=white,inner sep=1.5pt}]
\draw[->] (0,0) -- (29,0);
\draw[->] (0,0) -- (0,10.3) node[above] {$|x(t)|$};
\node[left] at (-.35,0) {$t$};
\draw[->] (0,-3.5) -- (29,-3.5);
\node[left] at (-.35,-3.5) {$t/3$};
\foreach \t in {0,6,9,21,27}{
  \draw[guide] (\t,0) -- (\t,-3.5);
  \draw (\t,-3.25) -- (\t,-3.75);
}
\node[reading,below=3pt] at (0,0) {$0$};
\node[reading,below=3pt,xshift=-7pt] at (6,0) {$\omega_{i-1}=6$};
\node[reading,below=3pt,xshift=7pt] at (9,0) {$\alpha_i=9$};
\node[reading,below=3pt] at (21,0) {$21$};
\node[reading,below=3pt] at (27,0) {$\omega_i=27$};
\node[below] at (0,-3.5) {$0$};
\node[below,xshift=-8pt] at (6,-3.5) {$L_{i-1}=2$};
\node[below] at (9,-3.5) {$3$};
\node[below,xshift=-12pt] at (21,-3.5) {$qL_{i-1}+b_i=7$};
\node[below] at (27,-3.5) {$L_i=9$};
\draw[target] (0,3) -- (23.4,10.8)
  node[right,orange!85!black] {$b_i+vt$};
\node[left,orange!85!black] at (0,3) {$3$};
\draw[earliest] (6,0) -- (13.5,7.5) -- (21,0);
\draw[actual] (0,0) -- (3,3) -- (6,0) -- (9,0) -- (18,9) -- (27,0);
\draw[thin,blue!65!black] (3,3.24) -- (3,5.75)
  node[above] {record $i-1$};
\node[above,blue!65!black,font=\footnotesize,inner sep=1.4pt] at (8,0) {wait};
\path (18,9) -- (27,0) node[pos=.52,sloped,above,blue!65!black] {record $i$};
\path (6,0) -- (13.5,7.5) node[pos=.55,sloped,above,black!75] {leave at $6$};
\foreach \t/\d in {13.5/7.5,18/9}
  \fill[orange!85!black] (\t,\d) circle (2.2pt);
\foreach \t in {6,9,27}{
  \fill[blue!65!black] (\t,0) circle (2pt);
  \fill[blue!65!black] (\t,-3.5) circle (2pt);
}
\foreach \y in {0,-3.5}
  \draw[thick,fill=white] (21,\y) circle (2pt);
\end{tikzpicture}
\caption{Two clocks for the same return. Here $v=1/3$, so $q=2$ and
the lower clock reads $t/3$. The preceding record ends at time $6$,
giving $L_{i-1}=2$. To attain $b_i=3$, the robot could leave at time
$6$ (dashed path) and return at time $21$. This earliest return gives
the lower bound $qL_{i-1}+b_i=2\cdot2+3=7$ on the lower clock.
The robot shown in blue waits until time $9$ and returns at time $27$,
so $L_i=9>7$.}
\label{fig:recordclocks}
\end{figure}

Figure~\ref{fig:recordclocks} shows the same return on two clocks.
The first gives the physical time $\omega_i$. The second starts at zero
and runs at $(1-v)/2$ times the rate of the first, so it reads
$L_i=(1-v)\omega_i/2$ at that return. We call this reading the
\emph{load}. This scale turns the term $2b_i/(1-v)$ in the return
bound into $b_i$.

Why does the dashed path give the lower bound? The robot can leave
no earlier than $\omega_{i-1}$. If it leaves then, runs at full speed
until it meets the line $b_i+vt$, and immediately runs back at full
speed, both travel inequalities in Lemma~\ref{lem:excursion} are
equalities. The earliest return therefore occurs at physical time
$q\omega_{i-1}+2b_i/(1-v)$, which the second clock records as
$qL_{i-1}+b_i$. Any delay can only increase $L_i$.
The next lemma also bounds the time of the subsequent encounter
on the opposite side.

\begin{lemma}[Record recurrence and pair deadline]\label{lem:record}
For one robot, let $b_i$ be its successive effective-reach records greater than $1$, let $\omega_i$ be the return time of record excursion $i$, and put $L_i=(1-v)\omega_i/2$, $L_0=0$, $b_0=1$, and $q=(1+v)/(1-v)$. These loads satisfy
\begin{equation}\label{eq:recordrec}
L_i\ge qL_{i-1}+b_i.
\end{equation}
If $b_{i-1}<D\le b_i$, any pair coverage of $D$ by this robot finishes no earlier than
\begin{equation}\label{eq:pairdeadline}
\frac{D+\omega_i}{1-v}.
\end{equation}
Every $D>1$ that this robot pair-covers belongs to one of these record ranges.
\end{lemma}
\begin{proof}
The record excursions are listed in chronological order. For $i>1$, record excursion $i-1$ ends when the robot returns to the origin at time $\omega_{i-1}$. Record excursion $i$ is a later excursion of the same robot, so it cannot begin before that return. Indeed, excursions are disjoint time intervals between visits to the origin. There may be waiting or discarded excursions between these two records, which only delays the next departure. Therefore
\[
\alpha_i\ge\omega_{i-1}.
\]
Equality is possible if the robot begins the next record excursion immediately upon returning from the preceding one. Applying Lemma~\ref{lem:excursion} to record excursion $i$ now gives the full recurrence calculation:
\[
\begin{aligned}
L_i=\frac{1-v}{2}\omega_i
&\ge q\frac{1-v}{2}\alpha_i+b_i\\
&\ge q\frac{1-v}{2}\omega_{i-1}+b_i
=qL_{i-1}+b_i.
\end{aligned}
\]
For the first record, $\alpha_1\ge0$ gives $L_1\ge b_1=qL_0+b_1$, because $L_0=0$. This proves~\eqref{eq:recordrec} for every record.

For $b_{i-1}<D\le b_i$, every earlier completed excursion has effective reach less than $D$. Hence neither hypothetical target was encountered earlier. The first encounter occurs on record excursion $i$, which stays on one side of the origin. Before encountering the opposite target, the robot must return at time $\omega_i$. If the opposite encounter occurs at time $t$, its distance from the origin and~\eqref{eq:lipschitz} give $t-\omega_i\ge D+vt$. Solving proves~\eqref{eq:pairdeadline}.

Finally, if $D>1$ is pair-covered, the excursion containing its first encounter must be completed before the opposite encounter. The first completed excursion whose reach is at least $D$ is a new global record, so $D$ belongs to its record range. A terminal excursion that never returns cannot be the first encounter for any pair-covered distance. The argument also covers trajectories with only finitely many record excursions.
\end{proof}

We now translate the deadline into an interval of possible initial distances. Suppose, toward a contradiction, that an algorithm has ratio $C$ smaller than the claimed optimum
\[
R_*=1+\frac{2}{1-v}q^\rho C_\rho,\qquad
\rho=\frac{2f+2-k}{k},\quad C_\rho=\frac{(1+\rho)^{1+\rho}}{\rho^\rho}.
\]
Choose a slightly more generous ratio $\lambda$ still below $R_*$. This small amount of slack will let us use open left endpoints without losing any pair-covered distance. Define the scaled deadline parameter $\mu$ by
\begin{equation}\label{eq:slack}
C<\lambda<R_*,\qquad \mu=\frac{(1-v)(\lambda-1)}2>0.
\end{equation}
There is no loss in taking $\lambda>1$, since $C\ge1$. Suppose the robot pair-covers $D\in(b_{i-1},b_i]$ by time $CD/(1-v)$. Lemma~\ref{lem:record} gives a lower bound on the time of the second encounter, while the assumed guarantee gives an upper bound. Hence
\[
\frac{D+\omega_i}{1-v}\le\frac{CD}{1-v}.
\]
Multiplying by the positive number $(1-v)/D$ proves the first inequality:
\[
1+\frac{\omega_i}{D}\le C<\lambda.
\]
To obtain the second one, subtract $1$ and multiply by $D>0$:
\[
\omega_i\le(C-1)D<(\lambda-1)D.
\]
The definitions of $L_i$ and $\mu$ then give
\[
L_i=\frac{1-v}{2}\omega_i
<\frac{(1-v)(\lambda-1)}2D=\mu D.
\]
Dividing by $\mu>0$ yields
\[
D>\frac{L_i}{\mu}.
\]
Therefore every $D>1$ that this robot pair-covers \emph{by time $CD/(1-v)$} lies in one of the intervals
\begin{equation}\label{eq:intervals}
I_i=\left(\max\left\{b_{i-1},\frac{L_i}{\mu}\right\},\ b_i\right],
\end{equation}
with empty intervals omitted. These intervals are disjoint for each robot. The strict slack $\lambda>C$ gives $D>L_i/\mu$ even when the second encounter occurs exactly at the original deadline $CD/(1-v)$. The other strict inequality, $D>b_{i-1}$, comes from the record ranges themselves: a boundary distance $D=b_{i-1}>1$ belongs to the preceding range, whose right endpoint is closed. Thus no pair-covered distance greater than $1$ is lost at either type of boundary.

By Lemma~\ref{lem:pair}, the intervals of all robots cover every point of $(1,\infty)$ at least $s$ times, with distinct robots supplying the multiplicity. We now show that such a cover is impossible when $\lambda<R_*$.

\begin{figure}[htbp]
\centering
\begin{tikzpicture}[x=1cm,y=.8cm,font=\small,>=Latex]
\draw[->] (.4,0)--(11,0) node[right] {$D$};
\foreach \x/\lab in {1/1,3/{b_{i-1}},6/{L_i/\mu},10/{b_i}}{\draw (\x,.1)--(\x,-.1) node[below] {$\lab$};}
\draw[line width=2pt,gray!45] (3,1)--(10,1);
\node[above] at (6.5,1) {new initial distances reached in record $i$};
\draw[line width=2.5pt,blue!65!black] (6,.35)--(10,.35);
\draw[draw=blue!65!black,fill=white,line width=.8pt] (6,.35) circle(2.5pt);
\fill[blue!65!black] (10,.35) circle(2.5pt);
\draw[<->] (3,-1)--(6,-1) node[midway,below] {deadline too early};
\node[below,blue!65!black] at (8,-.75) {$I_i=(L_i/\mu,b_i]$};
\end{tikzpicture}
\caption{The open circle excludes the left endpoint of $I_i$, and the filled circle includes its right endpoint. A possible record interval when $b_{i-1}<L_i/\mu<b_i$. Distances in $(1,b_{i-1}]$ belong to earlier record ranges. In the new range, distances at or below $L_i/\mu$ cannot meet the stricter guarantee $C<\lambda$. If $L_i/\mu\le b_{i-1}$, the whole new range is retained; if $L_i/\mu\ge b_i$, the interval is empty.}\label{fig:recordinterval}
\end{figure}
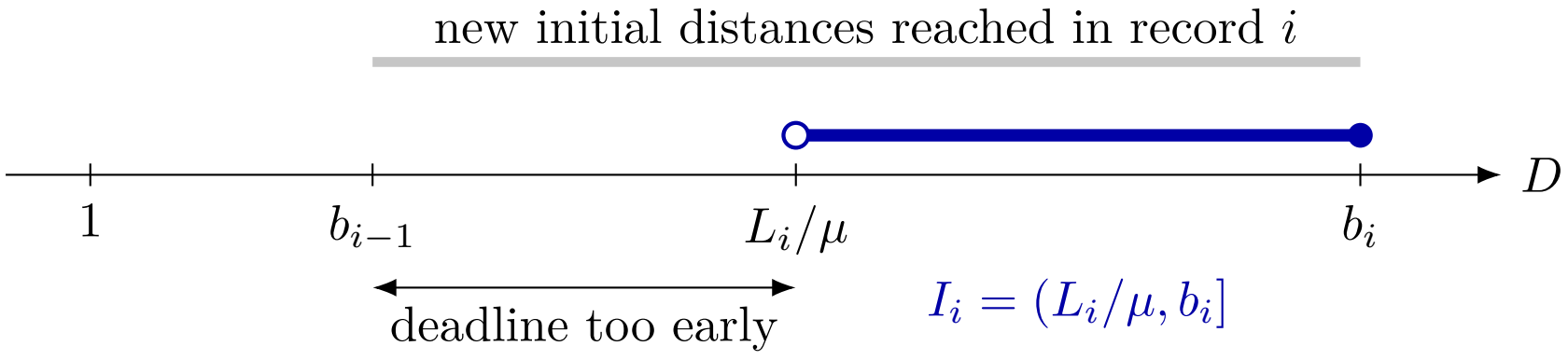

Figure~\ref{fig:recordinterval} summarizes the interval restriction. Its horizontal axis is the initial distance $D$, not time or physical position. The interval is an \emph{outer bound}: a distance lying inside it need not actually be pair-covered by this robot. Conversely, every $D>1$ that this robot pair-covers by the deadline lies in one of its intervals. Allowing extra coverage makes our lower-bound task harder, so impossibility for these larger intervals suffices.

\subsection{Extracting an exact cover and reducing the loads}
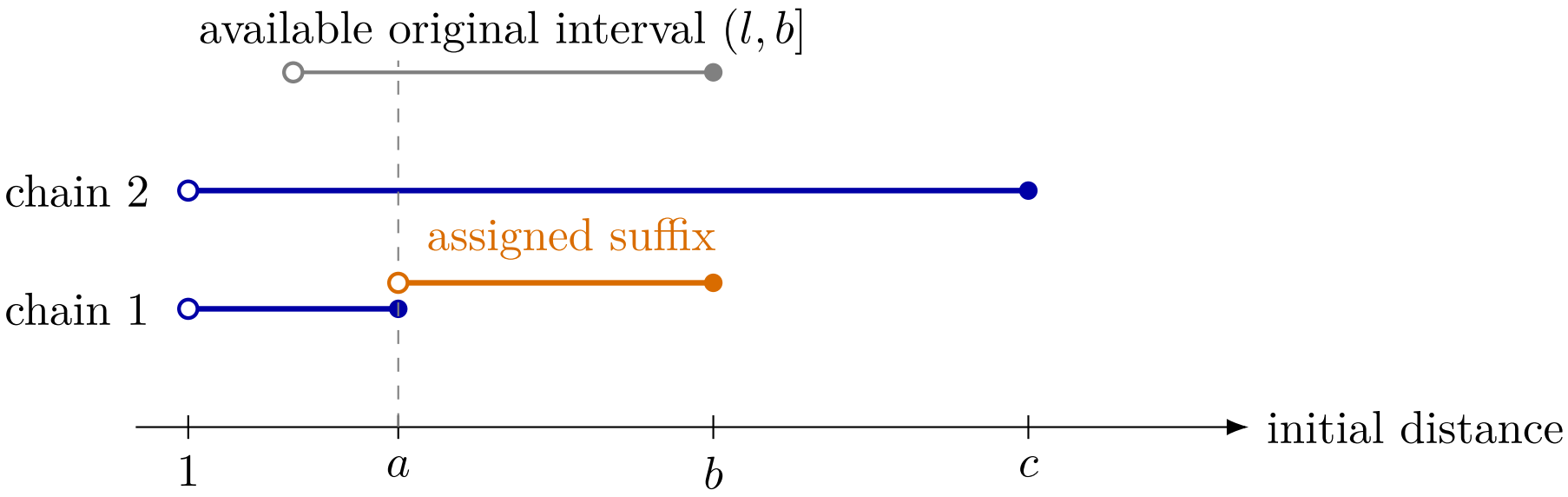
\begin{figure}[t]
\centering
\begin{tikzpicture}[x=.8cm,y=.9cm,>=Latex,font=\small]
\draw[->] (.5,0)--(11.1,0) node[right] {initial distance};
\foreach \x/\lab in {1/1,3/a,6/b,9/c}{\draw (\x,.1)--(\x,-.1) node[below] {$\lab$};}
\node[left] at (.8,1) {chain 1};
\node[left] at (.8,2) {chain 2};
\draw[very thick,blue!65!black] (1,1)--(3,1);
\draw[very thick,blue!65!black] (1,2)--(9,2);
\foreach \y/\xx in {1/3,2/9}{
  \draw[draw=blue!65!black,fill=white,line width=.8pt] (1,\y) circle(2pt);
  \fill[blue!65!black] (\xx,\y) circle(2pt);
}
\draw[dashed,gray] (3,0)--(3,3.1);
\draw[very thick,orange!85!black] (3,1.22)--(6,1.22);
\draw[thick,gray] (2,3)--(6,3);
\draw[draw=gray,fill=white,line width=.8pt] (2,3) circle(2pt);
\fill[gray] (6,3) circle(2pt);
\node[above] at (4,3) {available original interval $(l,b]$};
\draw[draw=orange!85!black,fill=white,line width=.8pt] (3,1.22) circle(2pt);
\fill[orange!85!black] (6,1.22) circle(2pt);
\node[above,orange!85!black] at (4.65,1.27) {assigned suffix};
\end{tikzpicture}
\caption{One extension in the exact-cover construction, illustrated for $s=2$. At $a$, the blue interval ends with a closed dot. The orange suffix, drawn slightly higher, starts with an open circle. An available original interval beginning at $l\le a$ is truncated to $(a,b]$, replacing endpoint $a$ by $b$. The other endpoint $c$ is unchanged. Original intervals of each robot are disjoint, so this operation preserves distinct-robot coverage.}\label{fig:intervals}
\end{figure}

We currently have coverage at least $s=2f+2-k$ times, possibly with unnecessary overlaps. The potential argument is easier to follow if we arrange exactly $s$ continuous chains of intervals, each starting at $1$ and extending indefinitely to the right. A chain is only a way of organizing intervals; its successive intervals may come from different robots. We are allowed to discard intervals and shorten them on the left, but keep their right endpoints. Figure~\ref{fig:intervals} shows one step.

\begin{lemma}[Exact-cover extraction]\label{lem:extract}
Let $s>0$ be the required number of distinct-robot covers, let $q=(1+v)/(1-v)\ge1$, and let $\mu>0$ be the scaled deadline parameter. Suppose the intervals $I_i=(\max\{b_{i-1},L_i/\mu\},b_i]$ from the robot records cover every $D>1$ at least $s$ times, and each robot's loads satisfy $L_i\ge qL_{i-1}+b_i$. One can select intervals and increase some of their left endpoints to obtain an exact $s$-fold cover of $(1,\infty)$. The assigned intervals of each robot remain disjoint and keep their original right endpoints. If a robot's retained right endpoints are $c_1,c_2,\ldots$, define
\begin{equation}\label{eq:reducedload}
\widehat L_0=0,\qquad \widehat L_j=q\widehat L_{j-1}+c_j.
\end{equation}
Every assigned interval $(a_j,c_j]$ of this robot satisfies
\begin{equation}\label{eq:assignedineq}
\widehat L_j\le\mu a_j.
\end{equation}
\end{lemma}
\begin{proof}
The proof separates the organization of the cover from the load calculation. First, we show that only finitely many candidate intervals can start before any fixed distance. This will both justify choosing an interval immediately to the right of a chain endpoint and prevent infinitely many extensions from accumulating within a bounded distance. Second, we build $s$ chains by repeatedly extending one whose current endpoint is smallest. The original $s$-fold coverage supplies a further interval, and keeping its suffix makes it join the chosen chain without a gap. Third, we recompute each robot's loads using only its retained records. Discarding records can only reduce these loads, while moving left endpoints to the right makes the required inequality easier to satisfy. We now carry out these three steps.

\par\smallskip\noindent\textit{Step 1: exclude infinitely many intervals near a finite distance.}\ 
Only finitely many original intervals have left endpoint at most a given $B<\infty$. Such an interval has $L_i\le\mu B$, while~\eqref{eq:recordrec}, $q\ge1$, and $b_i>1$ imply $L_i\ge\sum_{j=1}^i b_j>i$. There are finitely many robots, so the assertion follows.

\par\smallskip\noindent\textit{Step 2: extend the chains.}\ 
Maintain $s$ chains, initially ending at $1$. Let $a$ be the smallest current endpoint, and choose one chain ending there. All previously assigned suffixes start at or before $a$, since the minimum endpoint never decreases. Thus, for any $D>a$, a previously selected original interval contains $D$ exactly when its assigned suffix does. The chosen chain ends at $a$, and each of the other $s-1$ chains covers $D$ at most once. Hence at most $s-1$ previously selected original intervals contain $D$. By Step~1 we can choose $D>a$ so close to $a$ that no original left endpoint lies in $(a,D)$. At least $s$ original intervals contain $D$, so one is unused. Write it as $(l,b]$. Then $l\le a<D\le b$. Assign its suffix $(a,b]$ to the chosen chain and replace the endpoint $a$ by $b$.

An interval newly selected this way cannot share a robot with an active interval covering the same region: original intervals of one robot are disjoint. Selected suffixes of a robot's intervals are therefore still disjoint. Each original interval is used at most once. Local finiteness excludes infinitely many extensions whose starting endpoints remain bounded. Consequently the minimum chain endpoint tends to infinity, every chain covers $(1,\infty)$ exactly once, and their union gives the required exact $s$-fold cover. Half-open intervals ensure that a chain does not double-count its joining points.

At each extension the minimum endpoint is replaced by a larger endpoint, so the successive starting endpoints never decrease. This also shows that the retained records of any one robot are selected in their original order. Once one of its later records is selected, the right endpoints of all its earlier records are at or behind the current starting endpoint and cannot provide a subsequent extension. Thus the construction order agrees with each robot's record order.

\par\smallskip\noindent\textit{Step 3: check the loads after discarding intervals.}\ 
For the load assertion, let $n_1<n_2<\cdots$ be the original record indices retained for one robot, so $c_j=b_{n_j}$. The original loads increase and obey~\eqref{eq:recordrec}. Inductively,
\[
L_{n_j}\ge qL_{n_{j-1}}+b_{n_j}\ge q\widehat L_{j-1}+c_j=\widehat L_j,
\]
with the first step interpreted using $L_0=0$ for $j=1$. An assigned left endpoint is at least the original left endpoint, which is at least $L_{n_j}/\mu$. This proves~\eqref{eq:assignedineq}.
\end{proof}

The reduced loads and assigned intervals are an abstract relaxation. They need not describe executable robot trajectories. Their existence is necessary for the alleged search algorithm, and that necessity is all the lower bound uses.

\subsection{The weighted potential argument}
We now state explicitly the interval-cover problem obtained from the search algorithm. The horizontal coordinate is the target's initial distance $D>1$. An assigned interval $(a,b]$ represents a range of these distances attributed to one robot. Recall that $s=2f+2-k>0$ is the required number of distinct-robot covers and that
\[
q=\frac{1+v}{1-v},\qquad
\mu=\frac{(1-v)(\lambda-1)}2,
\]
where $\lambda$ is slightly larger than the alleged algorithm's ratio $C$. Lemma~\ref{lem:extract} produces an arrangement with the following three properties.
\begin{enumerate}[leftmargin=*,label=(\roman*)]
\item \emph{Continuous coverage.} There are $s$ chains of finite half-open intervals $(a,b]$, with $b>a$. Each chain begins at $1$; each later interval begins where the previous one ends; and the endpoints tend to infinity. Thus each chain covers every $D>1$ exactly once.
\item \emph{Distinct robot labels.} Each interval is assigned to one of the $k$ robots. Intervals assigned to the same robot are disjoint. Consequently the $s$ chains cover each distance using $s$ different robots.
\item \emph{Weighted load restriction.} Each robot starts with reduced load $0$. Process its assigned intervals in increasing order of distance. If its current load is $W$ and its next interval is $(a,b]$, update the load to
\[
W'=qW+b.
\]
The updated load must satisfy $W'\le\mu a$, as in~\eqref{eq:assignedineq}. The factor $q$ and the added endpoint $b$ retain the cost of successive record excursions.
\end{enumerate}

The interval-cover question is whether these three requirements can hold for a given $\mu$. Our task is to prove the necessary condition
\[
\mu\ge q^{s/k}\frac{(1+s/k)^{1+s/k}}{(s/k)^{s/k}}
=q^\rho C_\rho,\qquad \rho=s/k.
\]
This is the threshold needed for the lower bound: the assumption $\lambda<R_*$ is exactly the opposite inequality $\mu<q^\rho C_\rho$. A search algorithm would have to produce such a cover, so proving that the cover is impossible below this threshold rules out that algorithm.

\paragraph{Road map for the rest of the proof.}
We inspect the cover one extension at a time, in the construction order of Lemma~\ref{lem:extract}. First, we compare all current robot loads with the smallest chain endpoint. The deadline restriction bounds every load by $\mu$ times that endpoint. Next, we combine the loads and endpoints into a positive product ratio, called the potential, and obtain a uniform upper bound for it. Extending one chain changes only one load and one endpoint, so we can compute exactly how the potential changes. A one-variable maximization then shows that, when $\mu$ is too small, every extension increases the potential by a fixed factor greater than $1$. Since the chains require infinitely many extensions, this growth contradicts the uniform upper bound. Finally, we check that using fewer than $k$ contributing robots cannot avoid the contradiction.

\paragraph{Details of what to keep track of.}
Let $\ell\le k$ be the number of robots that contribute at least one assigned interval. We need $\ell\ge s$, because coverage at each distance uses $s$ distinct robots. Ignore robots that supply no intervals and relabel the contributors $1,\ldots,\ell$ for this calculation.

Process the assigned intervals in the order of the chain-extension construction. This is an order by initial distance, \emph{not} by physical execution time. Begin after every contributing robot has supplied its first interval; this occurs after finitely many steps. Write $W_r$ for the current reduced load of contributing robot $r$, and $a_j$ for the current right endpoint of chain $j$:
\[
\underbrace{W_1,\ldots,W_\ell}_{\text{positive reduced robot loads}},
\qquad
\underbrace{a_1,\ldots,a_s}_{\text{current chain endpoints}},
\qquad a=\min_j a_j.
\]
The letter $W$ distinguishes these reduced bookkeeping loads from the actual return-time loads $L_i=(1-v)\omega_i/2$ used earlier. For an assigned interval $(u,b]$, Lemma~\ref{lem:extract} says that its robot's updated reduced load is at most $\mu u$.

Every robot's last assigned interval started at or before the current smallest endpoint $a$. Thus
\[
W_r\le\mu a\quad\text{for every robot }r,
\qquad a_j\ge a\quad\text{for every chain }j.
\]
These inequalities compare the accumulated burden of the robots with the distance covered by the chains.

We want a measure of ``robot burden divided by coverage progress.'' The geometric mean of the loads divided by the geometric mean of the endpoints has exactly this meaning:
\[
\frac{(W_1\cdots W_\ell)^{1/\ell}}{(a_1\cdots a_s)^{1/s}}.
\]
It is at most $\mu$ by the preceding inequalities. Raising it to the power $\ell s$ avoids fractional exponents and gives the potential
\begin{equation}\label{eq:potential}
\Phi
=\frac{\left(\prod_{r=1}^{\ell}W_r\right)^{\,s}}
{\left(\prod_{j=1}^{s}a_j\right)^\ell}.
\end{equation}
The exponents $s$ and $\ell$ balance the total powers in numerator and denominator. In particular, multiplying every load and endpoint by the same scale leaves $\Phi$ unchanged. So the potential measures imbalance, rather than merely increasing because we are searching farther from the origin. We have the uniform bound
\begin{equation}\label{eq:potbound}
0<\Phi\le\frac{(\mu a)^{\ell s}}{a^{s\ell}}=\mu^{\ell s}.
\end{equation}

The next assigned interval is $(a,b]$, with $b>a$. It extends a chain whose endpoint is the current minimum $a$. If the responsible robot has old load $W$, then its new load is $W'=qW+b$. Exactly one load and one endpoint change:
\[
\begin{array}{c|c|c}
&\text{before the extension}&\text{after the extension}\\\hline
\text{responsible robot's load}&W&W'=qW+b\\
\text{extended chain's endpoint}&a&b
\end{array}
\]
To see how this extension changes~\eqref{eq:potential}, let $P$ be
the product of the loads of the other $\ell-1$ robots and let $Q$ be
the product of the endpoints of the other $s-1$ chains. An empty
product equals $1$. Neither $P$ nor $Q$ changes during this extension.
Thus the old and new potentials are
\[
\Phi=\frac{(WP)^s}{(aQ)^\ell},
\qquad
\Phi'=\frac{(W'P)^s}{(bQ)^\ell}.
\]
Dividing by $\Phi$ means multiplying by its reciprocal. Grouping
the load factors together and the endpoint factors together gives
\[
\begin{aligned}
\frac{\Phi'}{\Phi}
&=\frac{(W'P)^s}{(bQ)^\ell}\,\frac{(aQ)^\ell}{(WP)^s}
=\left(\frac{W'P}{WP}\right)^s
  \left(\frac{aQ}{bQ}\right)^\ell
 =\left(\frac{W'}{W}\right)^s\left(\frac{a}{b}\right)^\ell.
\end{aligned}
\]
The endpoint factor contains $a/b$ because the endpoints occur in
the denominator of~\eqref{eq:potential}.
The first factor is the increase in burden; the second is the compensation from additional coverage. Our task is to show that, when $\mu$ is too small, this compensation can never be large enough.

For this one calculation, normalize lengths by the old endpoint $a$ and write
\[
x=\frac Wa,\qquad \mu_*=\frac{W'}a.
\]
Thus $x$ is the old load relative to the current distance, while $\mu_*$ is the new load relative to that distance. The assigned-interval bound gives $0<\mu_*\le\mu$, and $W'=qW+b$ gives $b/a=\mu_*-qx>0$. Consequently
\begin{equation}\label{eq:potratio}
\frac{\Phi'}{\Phi}
=\frac{\mu_*^s}{x^s(\mu_*-qx)^\ell},
\qquad 0<x<\frac{\mu_*}{q}.
\end{equation}
The symbols $x$ and $\mu_*$ are temporary variables for this single extension; they are not new parameters of the search algorithm.

We now ask how small the growth factor could possibly be. This is a one-variable maximization of its denominator. Allowing the whole interval $0<x<\mu_*/q$ only makes the denominator's maximum larger, so it gives a valid bound even though actual chain extensions also satisfy $b>a$.

\begin{lemma}[One-step potential growth]\label{lem:potgrowth}
Let $s\ge1$ be the number of covering chains, let $\ell\ge s$ be the number of contributing robots, and let $q\ge1$ and $0<\mu_*\le\mu$. For every normalized old load $x$ with $0<x<\mu_*/q$,
\begin{equation}\label{eq:growth}
\frac{\mu_*^s}{x^s(\mu_*-qx)^\ell}
\ge\frac{q^s(\ell+s)^{\ell+s}}{s^s\ell^\ell\mu_*^\ell}
\ge\frac{q^s(\ell+s)^{\ell+s}}{s^s\ell^\ell\mu^\ell}.
\end{equation}
In particular, if the last expression exceeds $1$, every extension after all contributors have appeared multiplies the potential by a factor uniformly greater than $1$.
\end{lemma}
\begin{proof}
The numerator $\mu_*^s$ is fixed, so minimizing the displayed quotient is the same as maximizing its positive denominator $x^s(\mu_*-qx)^\ell$. Taking a logarithm turns the product into a sum and does not change where its maximum occurs. Differentiation gives
\[
\frac{d}{dx}\log\bigl(x^s(\mu_*-qx)^\ell\bigr)
=\frac{s}{x}-\frac{\ell q}{\mu_*-qx}
=\frac{s\mu_*-q(s+\ell)x}{x(\mu_*-qx)}.
\]
The denominator of this derivative is positive on the permitted interval. Its numerator changes sign from positive to negative at
\[
x=\frac{s\mu_*}{q(\ell+s)}.
\]
This is therefore the unique maximum. At this point the two factors have bases
\[
x=\frac{s\mu_*}{q(\ell+s)},\qquad
\mu_*-qx=\frac{\ell\mu_*}{\ell+s}.
\]
The maximum denominator is
\[
\left(\frac{s\mu_*}{q(\ell+s)}\right)^s
\left(\frac{\ell\mu_*}{\ell+s}\right)^\ell
=\frac{s^s\ell^\ell\mu_*^{s+\ell}}{q^s(\ell+s)^{s+\ell}}.
\]
Dividing $\mu_*^s$ by this value proves the first inequality in~\eqref{eq:growth}. Replacing $\mu_*$ by the larger value $\mu$ in its denominator proves the second.
\end{proof}

As a check, take one robot, one chain, and a stationary target: $\ell=s=q=1$. The lemma says $\Phi'/\Phi\ge4/\mu$. If $\mu<4$, the potential grows by a fixed factor greater than $1$ forever, contradicting its upper bound $\mu$. Since in this case $\mu=(\lambda-1)/2$, we recover the familiar requirement $\lambda\ge9$. The general argument makes the same comparison with $\ell$ robots, $s$ chains, and the motion multiplier $q$.

We can now finish the lower bound. The only remaining issue is that not all $k$ robots need contribute intervals. We will show that using fewer contributing robots cannot weaken the necessary bound.

\begin{proof}[Proof of Theorem~\ref{thm:lower}]
Recall the parameters of the theorem and of the contradiction argument:
\[
\begin{aligned}
m&=f+1,&s&=2m-k>0,&\rho&=s/k,\\
q&=\frac{1+v}{1-v},&C_\rho&=\frac{(1+\rho)^{1+\rho}}{\rho^\rho},&
R_*&=1+\frac{2}{1-v}q^\rho C_\rho.
\end{aligned}
\]
The elementary bound $1$ follows because even an omniscient robot needs time $D/(1-v)$. Suppose an algorithm has ratio $C<R_*$, and choose
\[
C<\lambda<R_*,\qquad \mu=\frac{(1-v)(\lambda-1)}2.
\]
Lemmas~\ref{lem:redundancy} and~\ref{lem:pair} force pair coverage by at least $s$ robots for every $D>1$. Lemmas~\ref{lem:excursion} and~\ref{lem:record} give the load constraints and the covering intervals. Lemma~\ref{lem:extract} then supplies $s$ chains extending indefinitely, with reduced loads bounded by $\mu$ times their assigned left endpoints.

Let $\ell\le k$ be the number of robots contributing to these chains. The potential~\eqref{eq:potential} is positive after all $\ell$ contributors have appeared and is bounded above by $\mu^{\ell s}$. By Lemma~\ref{lem:potgrowth}, every further extension multiplies it by at least
\[
\delta=\frac{q^s(\ell+s)^{\ell+s}}{s^s\ell^\ell\mu^\ell}.
\]
There are infinitely many extensions, because finite intervals must cover arbitrarily large initial distances. If $\delta>1$, after $N$ further extensions the potential is at least $\Phi_0\delta^N$, where $\Phi_0>0$ is the potential just after the last contributor first appears. This lower bound tends to infinity with $N$. Thus $\delta\le1$ is necessary. Taking the positive $\ell$-th root and rearranging gives
\begin{equation}\label{eq:thresholdell}
\mu\ge q^{s/\ell}
\frac{(1+s/\ell)^{1+s/\ell}}{(s/\ell)^{s/\ell}}.
\end{equation}

To compare this with the desired expression involving $k$, consider, only for this comparison, the function
\[
G(z)=q^z\frac{(1+z)^{1+z}}{z^z},\qquad z>0.
\]
Its logarithmic derivative is
\[
\frac{d}{dz}\log G(z)
=\log q+\log(1+z)+1-\log z-1
=\log q+\log\frac{1+z}{z}>0.
\]
So $G$ is increasing. Since $\ell\le k$, we have $s/\ell\ge s/k=\rho$, and~\eqref{eq:thresholdell} implies
\[
\mu\ge G(s/\ell)\ge G(\rho)=q^\rho C_\rho.
\]
But the choice $\lambda<R_*=1+2q^\rho C_\rho/(1-v)$ gives
\[
\mu=\frac{(1-v)(\lambda-1)}2<q^\rho C_\rho,
\]
a contradiction. Therefore no deterministic algorithm has ratio less than $R_*$. This completes the proof of Theorem~\ref{thm:lower}.
\end{proof}

\subsection{Optimality}
To sum up we can now state as a corollary the main result of the paper which gives the exact value of the competitive ratio.

\begin{corollary}[Exact deterministic competitive ratio]\label{cor:optimal}
For $k$ robots starting at the origin, at most $f<k$ undetectable target-detection faults, and a target initially at unknown position $\pm D$, $D\ge1$, escaping at known speed $0\le v<1$, the optimum deterministic competitive ratio is
\begin{equation}\label{eq:final}
\CR_{\mathrm{det}}^{k,f}(v)=
\begin{cases}
1,&k\ge2f+2,\\[3pt]
\displaystyle 1+2\frac{(1+\rho)^{1+\rho}}{\rho^\rho}
\frac{(1+v)^\rho}{(1-v)^{1+\rho}},&f<k<2f+2,
\end{cases}
\end{equation}
where $\rho=(2f+2-k)/k$ in the second case. 
\end{corollary}
\begin{proof}
Theorem~\ref{thm:lower} bounds the ratio of every deterministic algorithm from below. Algorithm~\ref{alg:search} attains that bound by Theorem~\ref{thm:upper}, so the infimum in~\eqref{eq:cr} is attained.
\end{proof}
%

%

\section{Conclusion}\label{sec:conclusion}
We determined the optimal deterministic competitive ratio for first reliable interception of an outward-moving target by $k$ robots, when its speed $v<1$ is known and at most $f<k$ searchers with identical speeds may silently fail to detect it. 
An open question is how the optimal ratio changes when the robots have different known maximum speeds $v_1\ge\cdots\ge v_k>v$. With at most $f$ silent faults, the corresponding worst-case omniscient time is $D/(v_{f+1}-v)$. Indeed, sending all robots along the correct ray guarantees that one of the fastest $f+1$ succeeds by this time, and the adversary can silence the fastest $f$.

\paragraph{Acknowledgments.}
Research of Evangelos Kranakis was supported in part
by an NSERC Discovery Grant. This revision used AI assistance for proof
development, adversarial review, and manuscript preparation. The author takes full responsibility for the content of the paper.

\end{document}